\documentclass[10pt,a4paper]{article}

\usepackage[utf8]{inputenc}
\usepackage[T1]{fontenc}      
\usepackage[english]{babel}

\usepackage{stix2} 

\usepackage[left=2.30cm, right=2.30cm, top=2.30cm, bottom=2.30cm]{geometry}
\usepackage{setspace}
\usepackage{indentfirst}
\usepackage{amsmath,amssymb}
\usepackage{mathrsfs}
\everymath{\displaystyle}

\usepackage{graphicx}
\usepackage{float}
\usepackage{booktabs}
\usepackage{multirow}
\usepackage{array}
\usepackage{longtable}
\usepackage[table]{xcolor}    
\usepackage{subfig}

\definecolor{blue}{rgb}{0.45, 0.66, 0.76}
\definecolor{bluecite}{rgb}{0.0, 0.0, 1.0}
\definecolor{pycrimson}{HTML}{DC143C}
\definecolor{pydarkorange}{HTML}{FF8C00}
\definecolor{pydarkblue}{HTML}{00008B}

\newcolumntype{?}[1]{!{\vrule width #1}}
\newcolumntype{M}[1]{>{\centering\arraybackslash}m{#1}}
\newcolumntype{R}[1]{>{\raggedright\arraybackslash}m{#1}}

\usepackage[toc,page]{appendix}
\usepackage[nottoc]{tocbibind}
\usepackage{url}
\usepackage{etoolbox}
\usepackage[colorlinks=true, linkcolor=bluecite, citecolor=bluecite, urlcolor=bluecite]{hyperref} 

\apptocmd{\normalsize}{%
	\setlength{\abovedisplayskip}{15pt plus 2pt minus 4pt}%
	\setlength{\belowdisplayskip}{15pt plus 2pt minus 4pt}%
	\setlength{\abovedisplayshortskip}{15pt plus 2pt minus 4pt}%
	\setlength{\belowdisplayshortskip}{15pt plus 2pt minus 4pt}%
}{}{}

\usepackage{titlesec}
\titleformat*{\section}{\normalsize\bfseries}        
\titleformat*{\subsection}{\normalsize\bfseries} 
\titleformat*{\subsubsection}{\normalsize\itshape} 

\begin{document}
\thispagestyle{empty}
\onehalfspacing


\begin{center}
\singlespacing
\huge
\hfill

Evaluation of Explicit Algebraic Reynolds Stress Models for Turbulent Flow Simulations

\hfill
\end{center}


\begin{center}
\onehalfspacing
\normalsize
Thamires das Chagas Silva\footnote{PhD Student, Graduate Program in Space Sciences and Technologies, ITA; E-mail: th.daschagas@gmail.com.}

\small Instituto Tecnol\'{o}gico de Aeron\'{a}utica, 12228-900, S\~{a}o Jos\'{e} dos Campos, SP, Brazil \\[10pt]

\normalsize
João Luiz F.\ Azevedo\footnote{Senior Research Engineer, Aerodynamics Division, Departamento de Ci\^encia e Tecnologia Espacial, DCTA/IAE/ALA; E-mail: joaoluiz.azevedo@gmail.com. Fellow AIAA.}

\small Instituto de Aeron\'{a}utica e Espa\c{c}o, 12228-904, S\~{a}o Jos\'{e} dos Campos, SP, Brazil \\[35pt]
\end{center}


\begin{center}
\begin{minipage}{14cm}
\small
\onehalfspacing
Two explicit algebraic Reynolds stress models (EARSMs) are evaluated in the present work to simulate turbulent flows around aeronautical configurations. 
The paper solves the 3-D Reynolds-averaged Navier-Stokes (RANS) equations, coupled with appropriate turbulence closure models. 
Equations are discretized using a cell-centered, finite volume method for general unstructured grids. The main thrust of the work is to study the possible improvement in the representation of flight conditions in which there are shock waves, interaction between shock waves and boundary layers, or flows with separation. 
The present work is part of an effort concerned with evaluating the effects of more advanced turbulence models in the solution of such flows, at the same time that providing for a cost-effective flow simulation capability that could be used by industry. 
The test cases addressed in the paper, although still somewhat simplified, demonstrate that there is potential for improvement in the representation of transonic flows with shock waves with the use of the nonlinear turbulence models.
\end{minipage}
\end{center}

\hfill


\section{Introduction}
\label{sec:introduction}

The present work is part of an effort to validate the use of nonlinear turbulence models in aeronautical applications with a computational cost that could be used in daily engineering applications.
In particular, the research is interested in explicit algebraic Reynolds stress models (EARSMs).
The RANS formulation has been the powerhouse of the aeronautical industry in performing simulations of viscous and compressible flows for many decades.
Although there are other methodologies more accurate to solve viscous, compressible flows, such as large eddy simulations (LES), they are still too expensive for typical, everyday, industrial aeronautical applications.
Therefore, the expectation is that the RANS formulation should remain, for many more years \cite{duraisamySARumsey2017}, as the principal methodology used by industry due to its lower computational cost.

The formulation resulting from the Reynolds-averaging approach represents the mean behavior of the flow and, due to this averaging process, appears the well-known closure problem of turbulence \cite{pope}.
This problem consists of modeling an additional unknown property called the Reynolds stress tensor, $\tau_{ij}^t$, which is a symmetric rank-two tensor of velocity fluctuations.
By modeling this tensor, the effects of the turbulence are brought back in the solution, i.e., through an appropriate turbulence model.
This coupling between the mean equations and the turbulence model is called the RANS equations and the formulation should be able to deal with compressible, viscous flows.

The principal shortcoming and, at the same time, the challenge of the RANS formulation is how to model the Reynolds stress tensor.
The challenge is to obtain a turbulence model that is able to represent the physical effects from turbulence, that were filtered by the averaging process.
Typically, the more relevant turbulence model classes typically used are the linear eddy-viscosity models (EVMs), the nonlinear eddy-viscosity models (NLEVMs), and the Reynolds stress models (RSMs), and their names are directly related to the form in which the Reynolds stress tensor is modeled.
The EVMs assume the Boussinesq hypothesis, which states that the Reynolds stress tensor is linearly proportional to the strain rate tensor of the mean velocity field.
This relation is made through the turbulent eddy viscosity coefficient, $\mu_t$, correlating the two tensors, the Reynolds stress tensor and the strain rate tensor.
The Spalart-Allmaras \cite{spalart1994} and the SST models \cite{menter1994} are well-known examples of this approach.
This is the class of turbulence models most used nowadays by the aeronautical industry since it presents accurate results for complex geometries.
However, the Boussinesq hypothesis does not allow to incorporate anisotropy in the Reynolds stress tensor.
Therefore, in situations physically more complex, in which the anisotropy of the turbulent stresses are relevant, such as a boundary layer with an adverse pressure gradient or the interaction between a boundary layer and a shock wave on a transonic wing, the EVMs become inaccurate, and may even achieve wrong results.
In aeronautical applications, it is important to have a tool with computational efficiency, but accurate results are, obviously, extremely important.

One way to overcome the deficiency of the EVMs is to use NLEVMs.
This approach allows keeping the structure of a computational code based on EVMs, incorporating nonlinear terms between the Reynolds stress tensor and the strain rate tensor.
Because of that, nonlinear turbulence models can present an advantage to incorporating more complex physical effects, while keeping a computational cost similar to linear turbulence models.
The RSMs solve one transport equation for each component of the Reynolds stress tensor.
This approach removes the Boussinesq hypothesis, computing the Reynolds stress tensor directly.
Because RSMs are more advanced turbulence models, these models can enable considerably more accurate predictions of the turbulent flows.
However, the increasing computational cost is significant to daily industry applications.
Furthermore, RSMs have some difficulties in obtaining converged solutions for flows around complex geometries and need more mesh refinement in the region close to the wall.
Reference \cite{eisfeld} presents an example of these models.

Given this background, the present research has the motivation to work with nonlinear turbulence models for aeronautical applications, in particular, looking at the EARSM class of models.
An EARSM is formed by an eddy viscosity turbulence model plus a constitutive algebraic model to compute the anisotropy of the Reynolds stresses.
The most general way to obtain an EARSM is to perform an algebraic and explicit expansion of the Reynolds stress tensor as a function of the strain rate tensor and the rotation rate tensor of the mean flow.
This approach relates the Reynolds stress tensor explicitly to the mean flow field through algebraic nonlinear terms.
The result is a nonlinear turbulence model with a low increase in computational effort compared to eddy viscosity models of two equations.
The present study addresses two EARSMs, labeled here as NLBSL \cite{hellsten} and a modified version of this model, labeled as NLBSL-V2 \cite{thamires2021,thamires2022}.
The theoretical and numerical formulations are described in the next section.
The EARSMs formulations are described with more details in Sec.\ \ref{sec:turbulenceModels}.


\section{Physical Model and Numerical Methods}

\subsection{RANS Equations}

The flows of interest in the present work are modeled by the three-dimensional Reynolds-averaged Navier-Stokes equations.
In Cartesian coordinates, the 3-D RANS equations can be written as \cite{biga2009}
\begin{equation}\label{eq:NS}
\frac{\partial \mathbf{Q}}{\partial t} + \nabla \cdot \bigl( \mathbf{P}_e - \mathbf{P}_v \bigr) = 0 \ , \hspace{1cm} \mathbf{Q} = \bigl[ \rho \hspace{0.3cm} \rho u \hspace{0.3cm} \rho v \hspace{0.3cm} \rho w \hspace{0.3cm} e \hspace{0.3cm} \rho \mathcal{T}_1 \hspace{0.3cm} \rho \mathcal{T}_2 \bigr] ^T \ ,
\end{equation}

\noindent on which $\mathbf{Q}$ is the vector of conserved variables that defines the state of the fluid.
The variables $\mathcal{T}_1$ and $\mathcal{T}_2$ represent the properties given by the turbulence model, which will be presented with more details in Sec.\ \ref{sec:turbulenceModels}.
$\mathbf{P}_e$ and $\mathbf{P}_v$ are the inviscid and viscous flux vectors, respectively, defined as
\begin{equation}\label{eq:vectors_QPePv}
\mathbf{P}_e = 
\begin{Bmatrix}
	\rho   \mathbf{v} \\
	\rho u \mathbf{v} + p \hat{\iota}_x \\
	\rho v \mathbf{v} + p \hat{\iota}_y \\
	\rho w \mathbf{v} + p \hat{\iota}_z \\
	(e+p) \mathbf{v} \\
	\rho \mathcal{T} _1 \mathbf{v} \\
	\rho \mathcal{T} _2 \mathbf{v}
\end{Bmatrix} \ , \hspace{1cm}
\mathbf{P}_v =
\begin{Bmatrix}
	0 \\
	(\tau_{xj} + \tau_{xj}^t) \hspace{0.1cm} \hat{\iota}_j \\
	(\tau_{yj} + \tau_{yj}^t) \hspace{0.1cm} \hat{\iota}_j \\
	(\tau_{zj} + \tau_{zj}^t) \hspace{0.1cm} \hat{\iota}_j \\
	\beta_j \hspace{0.1cm} \hat{\iota}_j \\
	\mu_{diff_1} \mathcal{T}_{1,} \textsubscript{\textit{j}} \hat{\iota}_j \\
	\mu_{diff_2} \mathcal{T}_{2,} \textsubscript{\textit{j}} \hat{\iota}_j
\end{Bmatrix} \ .
\end{equation}

The shear-stress tensor, $\tau_{ij}$, is defined as
\begin{equation}
\tau_{ij} = \mu \biggl[ \biggl( \frac{\partial u_i}{\partial x_j} + \frac{\partial u_j}{\partial x_i} \biggr) - \frac{2}{3} \frac{\partial u_m}{\partial x_m} \delta_{ij} \biggr] \ ,
\end{equation}

\noindent where, $u_i$ and $x_i$ are the Cartesian velocity component and the Cartesian coordinate, respectively.
The molecular viscosity coefficient, $\mu$, is determined by the Sutherland law \cite{blazek2015}.
The viscous force work and heat transfer term, $\beta _j$, is written as $\beta_j = \tau_{ij} u_i - q_j$, where the heat conduction vector defined as
\begin{equation}
q_j = - \gamma \biggl( \frac{\mu}{Pr} + \frac{\mu_t}{Pr_t} \biggr) \frac{\partial (e_i)}{\partial x_j} \ .
\end{equation}

\noindent Here, $e_i$ is the internal energy, $\gamma$ is the specific heat ratio of air, and $Pr$ and $Pr_t$ are the Prandtl number and the turbulent Prandtl number, typically assumed as constants in aerodynamic calculations and with values, respectively, of $0.72$ and $0.9$ \cite{blazek2015}, considering the flow conditions of interest of this work.
The turbulent eddy viscosity, $\mu_t$, should be modeled by an appropriate turbulence model that, together with de $\tau_{ij}^t$ modeling, would be able to include the turbulence effects into the RANS equations.


\subsection{Numerical Formulation}

The RANS equations are solved in a cell-centered finite volume formulation,
\begin{equation}\label{eq:finitevolume}
\frac{\partial \mathbf{Q}_i}{\partial t} = - \frac{1}{V_i} \sum_{k=1}^{nf} 
\left[ \left( \mathbf{P}_{e_k} - \mathbf{P}_{v_k} \right) \cdot 
\mathbf{S}_k \right] \ ,
\end{equation}

\noindent where the $k$ subscript represents properties computed in the $k$-th face, and $nf$ is the total number of faces of the $i$-th control volume.
$\mathbf{S}_k$ indicates the area vector of the $k$-th face.
The derivation of the Eq.\ \eqref{eq:finitevolume} assumes constant fluxes through volume faces and the usual cell-centered interpretation for the conserved properties, $\mathbf{Q}_i$, inside of the $i$-th volume.
The convective fluxes are discretized by the Roe flux-difference splitting scheme \cite{roe1981}.
Thus the inviscid flux through the $k$-th face is written as
\begin{equation}\label{eq:roe}
\mathbf{P}_{e{k}} \cdot \mathbf{S}_k = \frac{1}{2} \bigl[ \mathbf{P}_e \bigl( \mathbf{Q}_L \bigr) + \mathbf{P}_e \bigl( \mathbf{Q}_R \bigr) \bigr] \cdot \mathbf{S}_k - \frac{1}{2} \bigl| \tilde{\mathbf{A}}_k \bigr| \bigl( \mathbf{Q}_R - \mathbf{Q}_L \bigr) \bigl| \mathbf{S}_k \bigr| \ ,
\end{equation}

\noindent with R and L subscripts indicating the right and left cells to the $k$-th face, respectively, and $\bigl| \tilde{\mathbf{A}} \bigl|$ is the Roe matrix.
The form of this matrix can be seen in Ref.\ \cite{biga2009}.

The property values on the $k$-th face are obtained by a linear reconstruction of the primitive properties at the control volume faces.
This is made using a MUSCL scheme \cite{vanleer1979}, so the primitive properties, $\mathbf{q} = \bigl\{ \rho \hspace{0.3cm} u \hspace{0.3cm} v \hspace{0.3cm} w \hspace{0.3cm} e_i \hspace{0.3cm} \mathcal{T}_1 \hspace{0.3cm} \mathcal{T}_2 \bigr\}$, are reconstructed as
\begin{equation}\label{eq:vanLeer}
(\mathbf{q}_L)_k = \mathbf{q}_i + \mathbf{\psi}_i \nabla \mathbf{q}_i \cdot \mathbf{\vec{r}}_{ki} \ , \hspace{1cm} 
(\mathbf{q}_R)_k = \mathbf{q}_{m} + \mathbf{\psi}_{m} \nabla \mathbf{q}_{m} \cdot \mathbf{\vec{r}}_{km} \ ,
\end{equation}

\noindent where $\mathbf{\psi}$ is the limiter in each control volume, $\mathbf{\vec{r}}_{ki}$ and $\mathbf{\vec{r}}_{km}$ are the distance vectors from the $i$-th or $m$-th control volume centroid to the $k$-th face centroid, and $\nabla \mathbf{q}_i$ and $\nabla \mathbf{q}_m$ are the gradients computed for the $i$-th volume and its neighboring $m$-th volume, respectively.
The limiter used in this work is the van Albada limiter function extended for the multidimensional case \cite{biga2005,biga2012}.

The construction of the viscous fluxes in the volume faces needs the value of $\mathbf{Q}$ property gradients at the volume faces.
First, the gradients are computed as cell-averaged gradients by the Green-Gauss theorem, which can be written as
\begin{equation}\label{eq:greengauss}
\bigg( \frac{\partial \phi}{\partial x} \bigg) _i = \frac{1}{V_i} \int_{V_i} \frac{\partial \phi}{\partial x} dV = \frac{1}{V_i} \int_{S_i} \phi \hat{n}_x \cdot dS \ ,
\end{equation}

\noindent where $\phi$ is a property of the $i$-th volume, $\hat{n}_x$ is the component in the $x$ direction of the outward unit normal vector, $V_i$ is the cell volume and $S_i$ is the external face area. 
Then, the cell-centered gradient of the $i$-th volume is extrapolated to the $k$-th volume face through a scheme based on Refs.\ \cite{blazek2015,cary2009,fredericoAVIATION2023}.
This scheme to obtain the property gradients at the volume faces \cite{thamires2021,thamires2022} is written as
\begin{equation}\label{eq:gradienteGaldino}
\big( \nabla \phi \big) _k = \big( \nabla \phi \big) _{V00} - \bigg[ \big( \nabla \phi \big) _{V00} \cdot \frac{\vec{r}_k}{|\vec{r}_k|} - \frac{\phi_j - \phi_i}{|\vec{r}_k|} \bigg] \frac{\vec{r}_k}{|\vec{r}_k|} \ ,
\hspace{0.3cm}  \big( \nabla \phi \big) _{V00} = \frac{1}{V_i + V_j} \big( V_i \nabla \phi _i + V_j \nabla \phi_j \big) \ .
\end{equation}
\noindent Here, the $i$ and $j$ subscripts represent the cell to the left and the cell to the right of the $k$-th face, respectively, and $\vec{r}_k$ is the distance between the cell centroids that share the same $k$-th face. 
The time march is made with an implicit Euler scheme \cite{biga2009} and the linear system is solved by a symmetric Gauss-Seidel iterative method \cite{biga2009}.


\section{Explicit Algebraic Reynolds Stress Models}
\label{sec:turbulenceModels}

The turbulence effects are included into the RANS equations by the Reynolds stress tensor modeling, $\tau_{ij}^t$.
For an EARSM, the Reynolds stress tensor modeling consists of an eddy viscosity model with a constitutive algebraic model to compute the anisotropy of the Reynolds stresses.
The two EARSMs addressed in this work use the constitutive algebraic model derived by Wallin and Johansson, which is discussed in Sec.\ \ref{sec:WallinJohansson}.
This constitutive algebraic model is integrated with the eddy viscosity model calibrated by Hellsten \cite{hellsten}, referred to here as NLBSL, which is presented in the Sec.\ \ref{sec:Hellsten}.
The modified model, the NLBSL-V2, is discussed in the same section.


\subsection{The Constitutive Algebraic Model}
\label{sec:WallinJohansson}

To incorporate anisotropy effects in an EARSM, usually, the Reynolds stress tensor is divided into an isotropic part and another anisotropic part.
This can be written as
\begin{equation}\label{eq:tensorReynoldsdividido}
\tau _{ij}^t = 2 C_{\mu}^{\text{\textit{eff}}} \rho k \tau S_{ij} - \frac{2}{3}\rho k \delta_{ij} - \rho k a_{ij}^{(ex)} \ ,
\end{equation}

\noindent where $\tau$ is a characteristic time of the turbulence, $S_{ij}$ is the strain rate tensor, and $a_{ij}^{(ex)}$ is the extra anisotropy tensor.
The isotropic part is determined by the eddy viscosity model, although the definition of the effective coefficient, $C_{\mu}^{eff}$, is to be made by the constitutive model.
The constitutive model also determines the anisotropy tensor.
The most general form for this anisotropic tensor as a function of the strain rate tensor and of the rotation rate tensor, $S_{ij}$ and $\Omega_{ij}$, respectively, consist of ten tensorially independent groups \cite{wallinjohansson2000}, in which all higher-order tensor combinations can be reduced with the aid of the Caley-Hamilton theorem to
\begin{align}\label{eq:aij}
\textbf{a} & = \beta_1 \tilde{\textbf{S}} + \beta_2 \bigg( \tilde{\textbf{S}^2} 
- \frac{1}{3} II_S \textbf{I} \bigg) + \beta_3 \bigg( \tilde{\mathbf{\Omega}}^2 
- \frac{1}{3} II_{\Omega} \textbf{I}\bigg) + \beta_4 \bigg(\tilde{\textbf{S}} 
\tilde{\mathbf{\Omega}} - \tilde{\mathbf{\Omega}} \tilde{\textbf{S}} \bigg) 
\nonumber \\
& + \beta_5 \bigg( \tilde{\textbf{S}^2} \tilde{\mathbf{\Omega}} - 
\tilde{\mathbf{\Omega}} \tilde{\textbf{S}^2}\bigg) + \beta_6 
\bigg(\tilde{\textbf{S}} \tilde{\mathbf{\Omega}}^2 + \tilde{\mathbf{\Omega}}^2 
\tilde{\textbf{S}} - \frac{2}{3}IV \hspace{0.1cm} \textbf{I} \bigg) + \beta_7 
\bigg( \tilde{\textbf{S}^2} \tilde{\mathbf{\Omega}}^2 + 
\tilde{\mathbf{\Omega}}^2 \tilde{\textbf{S}^2} - \frac{2}{3} V \hspace{0.1cm} 
\textbf{I}\bigg) \nonumber \\
& + \beta_8 \bigg( \tilde{\textbf{S}} \tilde{\mathbf{\Omega}} 
\tilde{\textbf{S}^2} - \tilde{\textbf{S}^2} \tilde{\mathbf{\Omega}} 
\tilde{\textbf{S}}\bigg) + \beta_9 \bigg( \tilde{\mathbf{\Omega}} 
\tilde{\textbf{S}} \tilde{\mathbf{\Omega}}^2 - \tilde{\mathbf{\Omega}}^2
\tilde{\textbf{S}} \tilde{\mathbf{\Omega}}\bigg) + \beta_{10} \bigg( 
\tilde{\mathbf{\Omega}} \tilde{\textbf{S}^2} \tilde{\mathbf{\Omega}}^2 - 
\tilde{\mathbf{\Omega}}^2 \tilde{\textbf{S}^2} \tilde{\mathbf{\Omega}}\bigg)\ .
\end{align}

\noindent Here, the tensorial notation is used, where $\mathbf{\Tilde{S}} = \tau S_{ij}$, $\mathbf{\Tilde{\Omega}} = \tau \Omega_{ij}$, and $\mathbf{I}$ is the identity tensor.
The $\beta$ coefficients can be obtained in terms of the five independent invariants, 
\begin{align}\label{eq:invariantes}
II_{S} = \text{tr} \big\{ \tilde{\textbf{S}^2} \big\}, \hspace{0.5cm} 
II_{\Omega} = \text{tr} \big\{ \tilde{\mathbf{\Omega}}^2 \big\}, \hspace{0.5cm}
III_{S} = \text{tr} \big\{ \tilde{\textbf{S}^3} \big\}, \hspace{0.5cm} 
IV = \text{tr} \big\{ \tilde{\textbf{S}} \tilde{\mathbf{\Omega}}^2 \big\}, 
\hspace{0.5cm} V = \text{tr} \big\{ \tilde{\textbf{S}^2} 
\tilde{\mathbf{\Omega}}^2 \big\} \ ,
\end{align}

\noindent where tr\{\} denotes the trace of the tensor.
Therefore, the explicit solution of the Eq.\ \eqref{eq:aij} depends on the determination of the $\beta$ coefficients.
The explicit solution obtained by Wallin and Johansson \cite{wallinjohansson2000} for the 3-D case reduced the anisotropy tensor for five tensorially independent groups, which are related to the $\beta$ coefficients, defined as
\begin{align}\label{eq:betacoeficientes}
&\beta_1 = - \frac{N(2N^2 - 7II_{\Omega})}{\mathscr{Q}}, \hspace{0.5cm} \beta_3 = - 
\frac{12N^{-1}IV}{\mathscr{Q}}, \hspace{0.5cm}  \nonumber \\
& \beta_4 = - \frac{2(N^2 - 2 II_{\Omega})}{\mathscr{Q}}, \hspace{0.9cm} \beta_6 = - 
\frac{6N}{\mathscr{Q}}, \hspace{0.9cm} \beta_9 = 	\frac{6}{\mathscr{Q}} \ ,
\end{align}

\noindent and all other $\beta$ coefficients are identically null.
The denominator, $\mathscr{Q}$, is defined as
\begin{equation}\label{eq:Q}
\mathscr{Q} = \frac{5}{6} \big(N^2-2II_{\Omega}\big)\big(2N^2-II_{\Omega}\big) \ .
\end{equation}

For 3-D cases, the expression for $N$ is a sixth-order equation, and no explicit solution can be found for it \cite{wallinjohansson2000}.
Therefore, the constitutive model in discussion  \cite{wallinjohansson2000} solved $N$ assuming 2-D mean flows, which leads to a cubic equation with an exact solution for $N$.
Then, the solution of the cubic equation, denominated $N_c$,  is used to obtain a solution for the 3-D cases through
\begin{equation}\label{eq:Nfinal}
N = N_c + \frac{162}{D} \bigg[ IV^2 + N_c^2 \bigg( V - \frac{1}{2} II_S 
II_{\Omega}\bigg)\bigg] \ ,
\end{equation}

\noindent where 
\begin{equation}\label{eq:dd}
D = 20 N_c^4 \bigg( N_c - \frac{1}{2} c_1'\bigg) - II_{\Omega} \big( 10N_c^3 + 
15 c_1' N_c^2\big) + 10 c_1' II_{\Omega} ^2 \ ,
\end{equation}

\noindent and where $c_1'$ is a constant defined by the model.
The anisotropic contribution, $a_{ij}^{(ex)}$, is given by Eqs.\ \eqref{eq:aij} and \eqref{eq:betacoeficientes}, subtracted by the isotropic part, as
\begin{align}\label{eq:aij_ex}
\textbf{a}^{(ex)} & = \beta_3 \bigg( \tilde{\mathbf{\Omega}}^2 - \frac{1}{3} 
II_{\Omega} \textbf{I}\bigg) + \beta_4 \bigg( \tilde{\textbf{S}} 
\tilde{\mathbf{\Omega}} - \tilde{\mathbf{\Omega}} \tilde{\textbf{S}} \bigg) 
\nonumber \\
& + \beta_6 \bigg( \tilde{\textbf{S}} \tilde{\mathbf{\Omega}}^2 + 
\tilde{\mathbf{\Omega}}^2 \tilde{\textbf{S}} - II_{\Omega} \tilde{\textbf{S}} - 
\frac{2}{3} IV \textbf{I} \bigg) + \beta_9 \bigg( \tilde{\mathbf{\Omega}} 
\tilde{\textbf{S}} \tilde{\mathbf{\Omega}}^2 - \tilde{\mathbf{\Omega}}^2 
\tilde{\textbf{S}} \tilde{\mathbf{\Omega}} \bigg) \ .
\end{align}

\noindent With this, the anisotropy tensor is completely defined.
The effective coefficient for Eq.\ \eqref{eq:tensorReynoldsdividido} is written as
\begin{equation}\label{eq:c_mu_eff} 
C_{\mu}^{eff} = - \frac{1}{2} \bigl( \beta_1 + II_{\Omega} \beta_6 \bigr) \ ,
\end{equation}

\noindent which indicates that it is a variable coefficient rather than a constant value, which is usually used in linear turbulence models of two equations as $C_{\mu} = 0.09$.
This constitutive algebraic model is used in the two EARSMs addressed in this work, the NLBSL and NLBSL-V2 turbulence models.


\subsection{Coupling with the Eddy Viscosity Model}
\label{sec:Hellsten}

The constitutive model presented in the previous section is coupled with the eddy viscosity model calibrated by Hellsten \cite{hellsten}.
Together, these formulations result in the nonlinear turbulence model referred to here as NLBSL model.
The eddy viscosity model was obtained from the $k-\omega$  model known as the BSL model \cite{menter1993}. 
The two transport equations are
\begin{align}\label{eq:kw_hellsten}
\frac{\partial (\rho k)}{\partial t} + \frac{\partial (\rho u_j k)}{\partial 
x_j} & = P_k - \beta ^{*} \rho \omega k + \frac{\partial}{\partial x_j} \bigg[ 
(\mu + \sigma_k \mu_t) \frac{\partial k}{\partial x_j}\bigg] \ , \nonumber \\[5pt]
\frac{\partial (\rho \omega)}{\partial t} + \frac{\partial (\rho u_j \omega)} 
{\partial x_j} & = \gamma \frac{\omega}{k} P_k - \beta \rho \omega^2 + \frac 
{\partial}{\partial x_j} \bigg[ (\mu + \sigma_{\omega}\mu_t) \frac{\partial 
\omega}{\partial x_j} \bigg] + \sigma_d \frac{1}{\omega} \text{max} \bigg(\frac 
{\partial k}{\partial x_j} \frac{\partial \omega}{\partial x_j}; 0 \bigg) \ .
\end{align}

\noindent The production term, $P_k$, is calculated as
\begin{equation}\label{eq:Pk}
P_k = \tau_{ij} ^t \frac{\partial u_i}{\partial x_j} \ ,
\end{equation}

\noindent where $\tau_{ij} ^t$ is the Reynolds stress tensor, defined by Eq.\ \eqref{eq:tensorReynoldsdividido}.
The constants of the model are computed through the blending function
\begin{equation}\label{eq:nlbsl_f}
F_1 = \text{tanh} (1.5 \text{arg}_1^4) \ ,
\end{equation}

\vspace{-30pt}

\begin{equation}
\text{arg}_1 = \text{min} \bigg[ \text{max} \bigg( \frac{\sqrt{k}}{\beta^* 
\omega d}; \frac{500 \nu}{d^2 \omega}\bigg); \text{arg}_2 \bigg] \ ,
\end{equation}

\vspace{-30pt}

\begin{equation}
\text{arg}_2 = \frac{20k}{\text{max} \big[ d^2 \big( \nabla k \cdot \nabla 
\omega\big) / \omega; \hspace{0.1cm} 200k_{\infty} \big]} \ ,
\end{equation}

\noindent such that any constant, $\phi$, is obtained by
\begin{equation}
\phi = F_1 \phi_1 + (1-F_1) \phi_2 \ .
\end{equation}

\noindent The NLSBL model was calibrated with the constants
\begin{equation}
\beta_1 = 0.0747, \hspace{0.5cm} \sigma_{k1} = 1.1 \hspace{0.5cm} 
\sigma_{\omega 1} = 0.53 \hspace{0.5cm} \gamma_1 = 0.518 \hspace{0.5cm} 
\sigma_{d1} = 1.0 \nonumber \hspace{0.3cm} \nonumber
\end{equation}

\vspace{-50pt}

\begin{equation}
\beta_2 = 0.0828, \hspace{0.5cm} \sigma_{k2} = 1.1 \hspace{0.5cm} 
\sigma_{\omega 2} = 1.0 \hspace{0.7cm} \gamma_2 = 0.44 \hspace{0.7cm} 
\sigma_{d2} = 0.4 \ ,
\end{equation}

\noindent and $\beta^*=0.09$ in Eq.\ \eqref{eq:kw_hellsten} .
The turbulent eddy viscosity coefficient, $\mu_t$, is defined as
\begin{equation}
\mu_t = C_{\mu}^{eff} \rho k \tau \ .
\end{equation}

Originally, the NLBSL model, just described, was calibrated for high-lift flows.
However, shock waves are fairly common in aeronautical applications, in which compressibility effects are strongly present.
Based on past research \cite{biga2009}, a modification was made in the original NLBSL model.
Usually, the $k-\omega$ turbulence models define $\mu_t$ as proportional to $k/\omega$.
The original NLBSL model multiplies the production term in the $\omega$ equation, Eq.\ \eqref{eq:kw_hellsten}, by $\omega/k$.
This is equivalent to defining the $\mu_t$ coefficient as in the BSL model, in which $\mu_t \propto \rho k/\omega$, and then dividing the production term in the $\omega$ equation by $\nu_t$.
In the SST model, the production term in the $\omega$ equation is divided directly by the $\nu_t$ coefficient.
Thus, this modification is implemented in the original NLBSL formulation, writing the $\omega$ equation as
\begin{equation} \label{eq:eq_omega_nlbsl2}
\frac{\partial (\rho \omega)}{\partial t} + \frac{\partial (\rho u_j \omega)} 
{\partial x_j} = \gamma \frac{P_k}{\nu_t} - \beta \rho \omega^2 + \frac 
{\partial}{\partial x_j} \bigg[ (\mu + \sigma_{\omega}\mu_t) \frac{\partial 
\omega}{\partial x_j} \bigg] + \sigma_d \frac{1}{\omega} \text{max} \bigg(\frac 
{\partial k}{\partial x_j} \frac{\partial \omega}{\partial x_j}; 0 \bigg) \ .
\end{equation}

\noindent Hence, the unique difference between this equation and the $\omega$ equation from the original NLBSL, Eq.\ \eqref{eq:kw_hellsten}, is in the production term.
For the $\omega$ equation written as in Eq.\ \eqref{eq:eq_omega_nlbsl2}, the EARSM is addressed in this work as NLBSL-V2 model.


\section{Results}

Three test cases have been addressed in the present investigation.
These test cases concern the subsonic flow over a flat plate, the transonic flow over an OAT15A airfoil and a initial study of the subsonic flow over the NACA 0012 airfoil.
The CFD code used for the present effort can only handle three-dimensional grids. 
Therefore, all the 2-D test cases discussed here are 2-D geometries with one extruded control volume in the spanwise direction, since, for such cases, there are no expectations that 3-D effects will be relevant in the solutions.


\subsection{Verification Case: Zero Pressure Gradient Flat Plate}

The first test case addressed here is one of the verification cases made available by the NASA Langley Research Center through the turbulence modeling resource (TMR) web page \cite{fptmr}.
The flow over the flat plate is set as fully turbulent at a Reynolds number of $Re=5\times10^6$, based on an unit of length.
The boundary conditions are freestream Mach number of $0.2$ at a temperature of $300$ K\@. The ratio of stagnation pressure to the reference static pressure at the inflow condition is $P_t/p_{ref}=1.02828$\@. Similarly, the dimensionless inflow stagnation temperature is $T_t/T_{ref}=1.008$\@. The outflow static pressure ratio is $p/p_{ref}=1.0$.
Here, the $t$ subscript represents stagnation values and $ref$ represents reference values, which are the freestream conditions.
The flat plate is represented as an adiabatic wall with non-slip condition.
The pressure gradient over the plate is zero.

The purpose of this test case is to verify the implementation of the turbulence models.
Since the NLBSL and NLBSL-V2 turbulence models are very similar to each other, with no significant difference between their implementations, only the NLBSL model results are shown for code verification purposes.
The results are compared to solutions obtained by the CFL3D NASA code using a version of SST turbulence model, named at TMR web page \cite{fptmr} as SST-Vm model.
The web page does not have results from the NLBSL model available for this case.
Since the objective of this study case is just to verify the implementation of the turbulence model, the comparison between these two different turbulence models is sufficient for such objective.
The meshes used are 3-D hexahedral grids also from the TMR web page, with 13056, 52224 and 208896 cells.

\begin{figure}[t!]
\centering
\subfloat[Coarse mesh: NLBSL model]{\includegraphics[trim={0.3cm 0.3cm 0.3cm 0.3cm},clip,width=.49\textwidth]{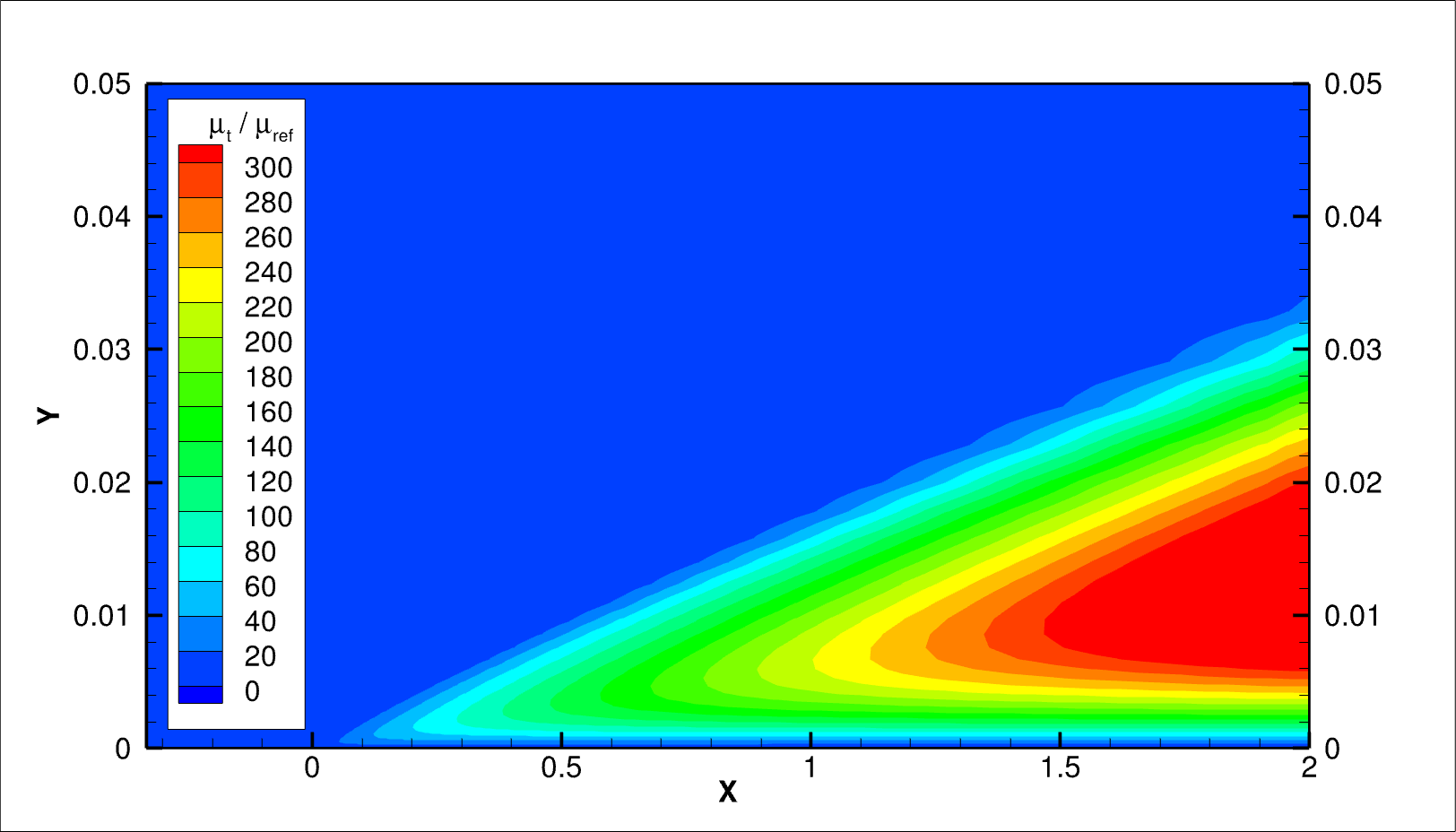}} \hspace{0.1cm}
\subfloat[Medium mesh: NLBSL model]{\includegraphics[trim={0.3cm 0.3cm 0.3cm 0.3cm},clip,width=.49\textwidth]{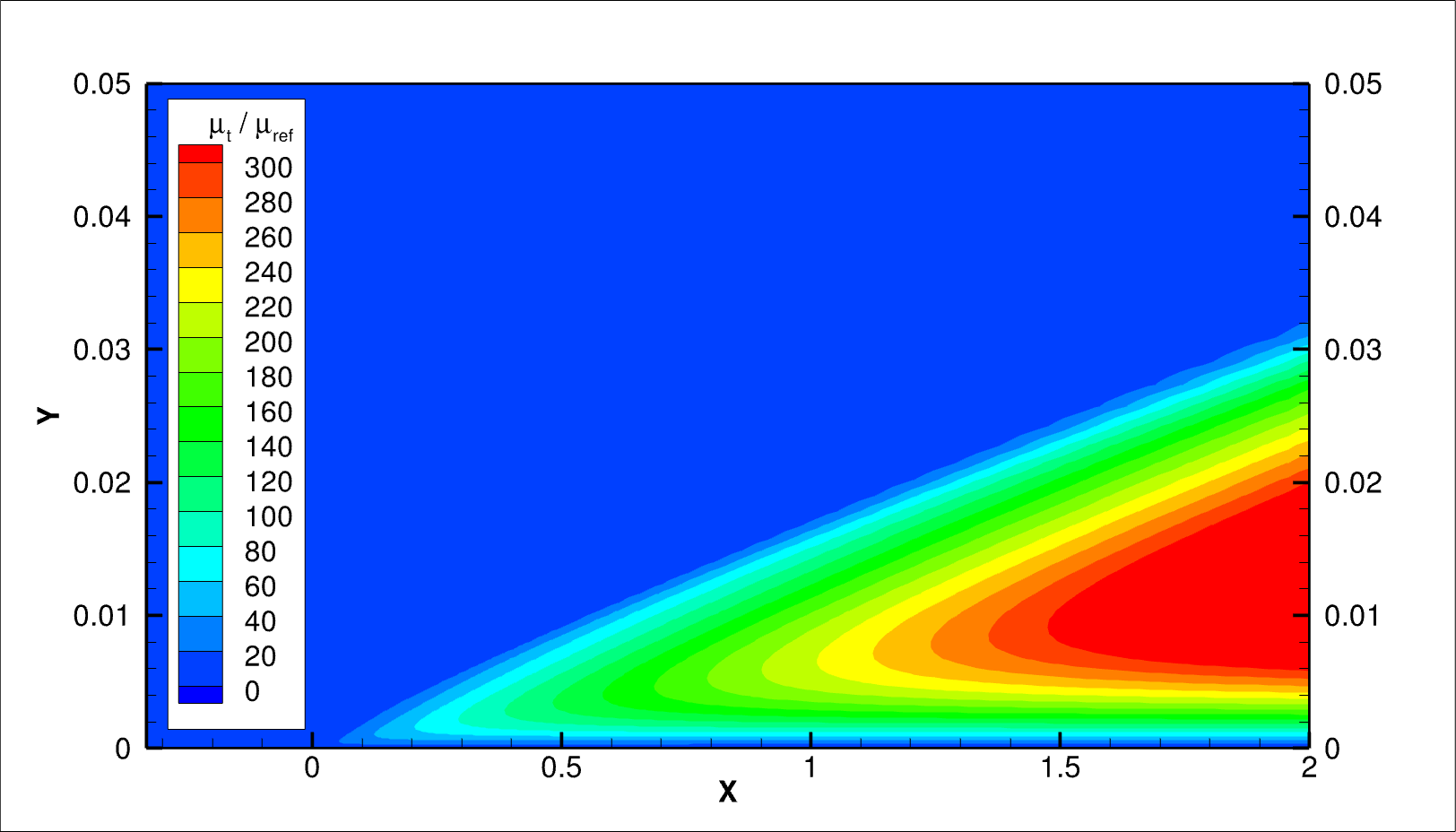}} \\[-5pt]
\subfloat[Fine mesh: NLBSL model]{\includegraphics[trim={0.3cm 0.3cm 0.3cm 0.5cm},clip,width=.49\textwidth]{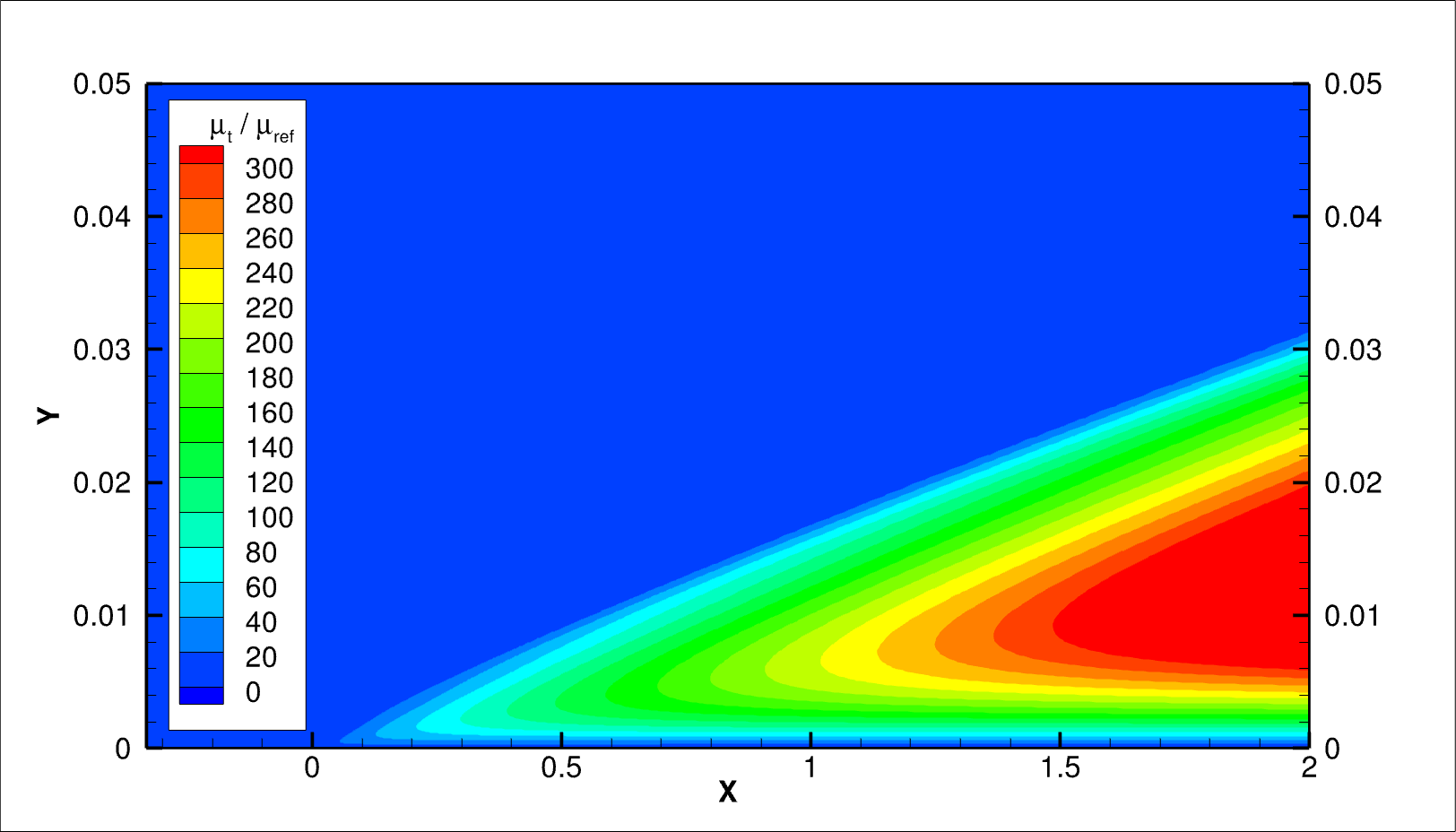}} \hspace{0.2cm}
\subfloat[Fine mesh: CFL3D Results]{\includegraphics[trim={0.3cm 0.3cm 0.3cm 0.3cm},clip,width=.48\textwidth]{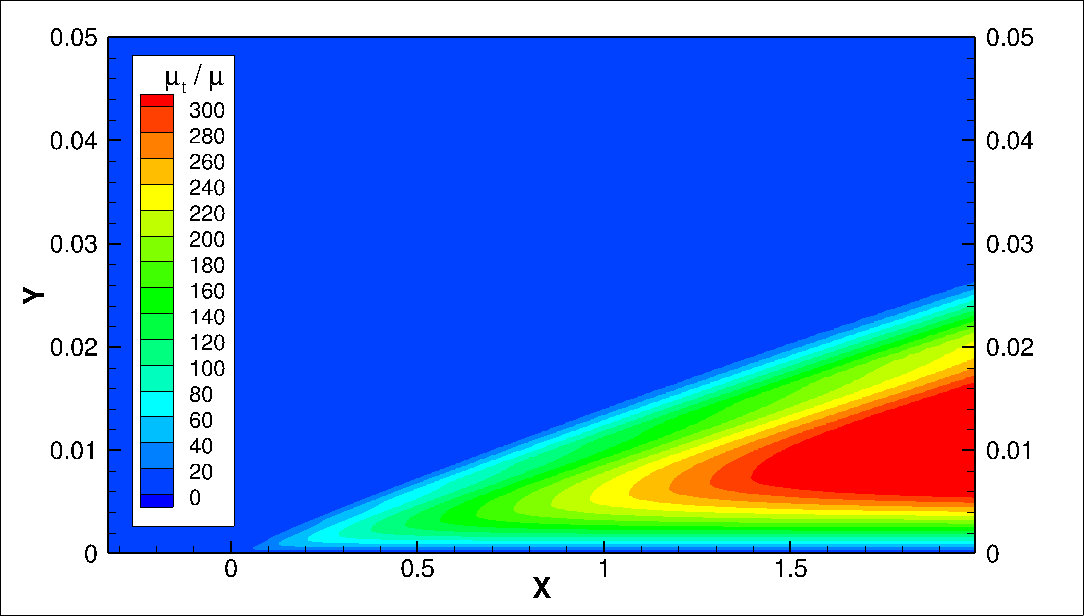}}
\vspace{-5pt}
\caption{Results for the $\mu_t / \mu$ field from flat plate. The NLBSL solutions are compared with the CFL3D solutions for implementation verification.}
\label{fig:fp_tmr_mut_contour}
\end{figure}

Figure \ref{fig:fp_tmr_mut_contour} shows the contours of $\mu_t / \mu$ for the three mesh levels and the reference results from the CFL3D code, as reported in Ref.\ \cite{fptmr}.
These visualizations represent the production of the turbulent viscosity coefficient near the wall along the flat plate.
By analyzing Figs.\ \ref{fig:fp_tmr_mut_contour}a, \ref{fig:fp_tmr_mut_contour}b and \ref{fig:fp_tmr_mut_contour}c, it is noted that there exists a mesh dependency in the solution.
The results obtained with the coarse mesh have a large diffusion of the $\mu_t$ production, but, while refining the mesh, the $\mu_t$ production field becomes better defined.
When comparing the results from the NLBSL turbulence model with the reference results, both obtained in the fine mesh, Figs.\ \ref{fig:fp_tmr_mut_contour}c and \ref{fig:fp_tmr_mut_contour}d, respectively, it is observed that the region where there is a significant production of turbulent viscosity coefficient has lower thickness in the CFL3D results.
Since the definition of $\mu_t$ is not the same for the turbulence models used to compute these results, it is expected that there could be slight differences in the contour distributions for the properties of the flow.
Furthermore, the numerical formulations are different in each code, in such a way that both physical modeling and numerical methods from the computational tools can affect the final solution, for instance, as this larger ``spreading'' of the $\mu_t$ contours, as seen in the present flow visualizations.
However, in spite of these comments, the results are qualitatively in good agreement.

\begin{figure}[b!]
\centering
\vspace{-10pt}
\includegraphics[trim={2.5cm 7.5cm 3cm 7.0cm},clip,width=.45\textwidth]{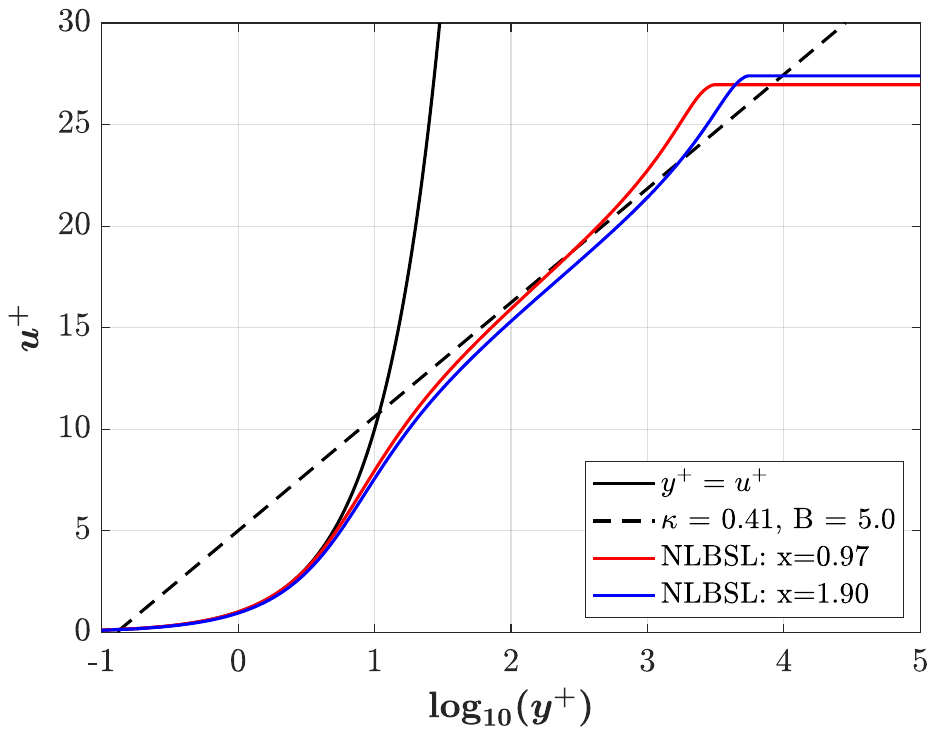}
\vspace{-3pt}
\caption{Logarithmic law of the wall and velocity profiles obtained with the NLBSL turbulence model using the fine mesh. The velocity profiles are from two different locations of the plate.}
\label{fig:fp_tmr_loglaw}
\end{figure}

Figure \ref{fig:fp_tmr_loglaw} displays the logarithmic law of the wall and the solution from the NLBSL turbulence model.
The dashed curve is given by
\begin{equation} \label{eq:log-law}
u^+ = \frac{1}{\kappa} \ln y^+ + B \ ,
\end{equation}

\noindent where $\kappa$ is the von Kárman constant, $\kappa = 0.41$, and $B$ is a constant given as $B=5.0$ \cite{pope}.
The red curve represents the velocity profile in the middle of the plate, roughly, and the blue curve is the velocity profile at the end of the plate.
The viscous sublayer region, $y^+ < 5$, is very well represented by the NLBSL model.
This region of the flow is dominated by the molecular viscosity, so the turbulence model should not affect the solution of this sublayer.
In the viscous wall region, i.e., while $y^+< 50$, the molecular viscosity is still significant.
For the log-law region, $y^+>30$, the velocity profiles follow the logarithmic law.
Outside the viscous wall region, $y^+>50$, the molecular effects are negligible because the flow became fully turbulent.
In this region, the total stress tensor is obtained essentially from the turbulence model, therefore having only the contribution of the turbulent stresses.
Based on these results, the authors are accepting that the implementation of the NLBSL and NLBSL-V2 turbulence models was successful.


\subsection{Transonic Flow over OAT15A Airfoil}
\label{sec:oat15a}

\begin{figure}[hbt!]
\centering
\subfloat[Coarse mesh: $100\times100$ cells.]{\includegraphics[trim={0.3cm 0.3cm 0.3cm 0.3cm},clip,width=.32\textwidth]{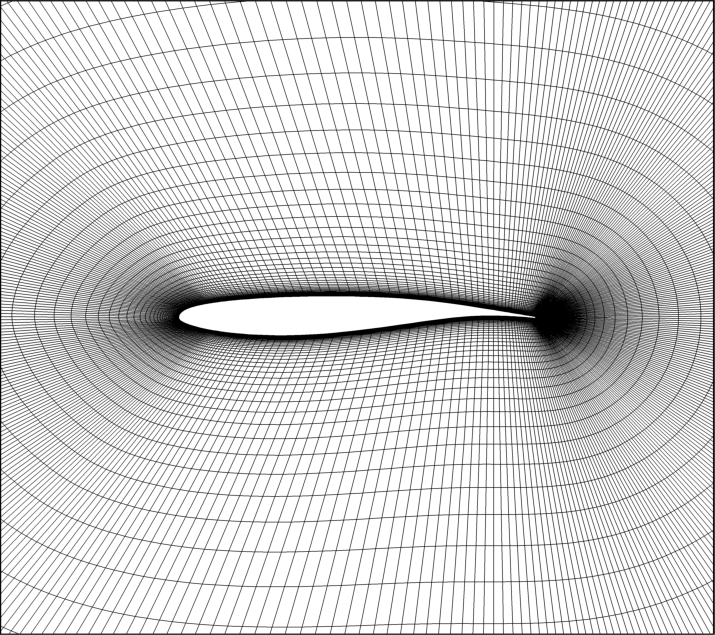}} \hspace{0.1cm}
\subfloat[Medium mesh: $150\times150$ cells.]{\includegraphics[trim={0.3cm 0.3cm 0.3cm 0.3cm},clip,width=.32\textwidth]{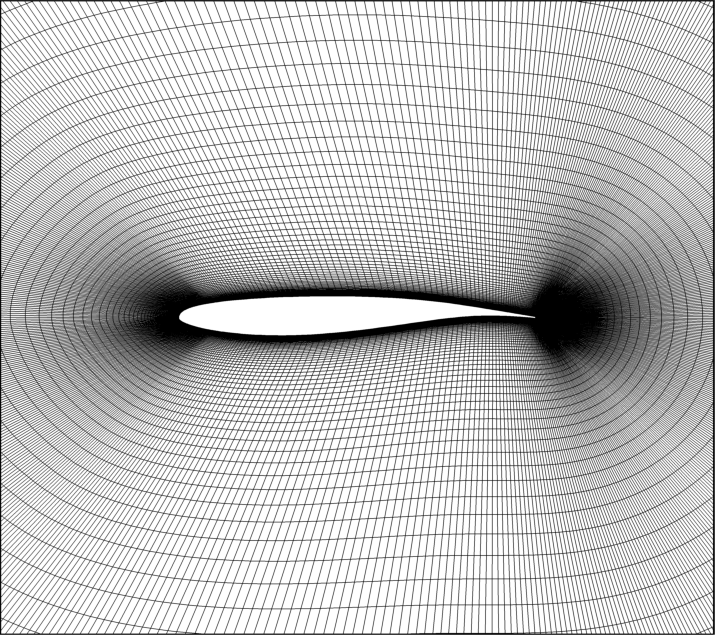}} \hspace{0.1cm}
\subfloat[Fine mesh: $225\times225$ cells.]{\includegraphics[trim={0.3cm 0.3cm 0.3cm 0.3cm},clip,width=.32\textwidth]{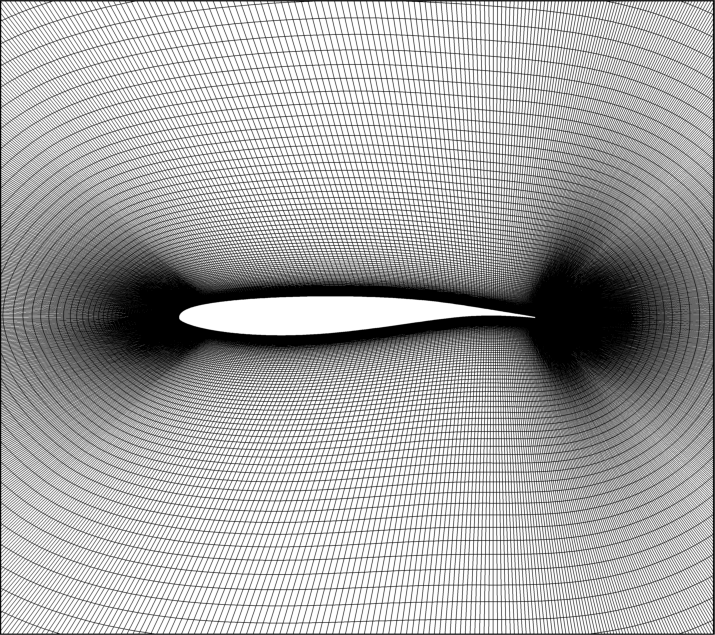}}
\caption{Visualization of the three meshes used for the OAT15A airfoil simulations.}
\label{fig:oat15a_meshes}
\vspace{-10pt}
\end{figure}

The second test case is the transonic flow over the OAT15A airfoil.
The main aerodynamic phenomena are the shock wave on the upper surface of the airfoil and the interaction between this shock and the boundary layer.
This case was chosen to investigate the effect of the anisotropy from EARSM models in the solution.
The case is labeled in Ref.\ \cite{oat15a} as case A-11, whose flow conditions are freestream Mach number $0.724$, $Re=3\times10^6$ based on the airfoil chord, which is assumed to have of $1$ m in length, air temperature of $246.66$ K, and the airfoil angle of attack is $1.15$ deg.
The study used three hexahedral mesh levels, with a global refinement factor of $1.5$ between each mesh level, and a $1.1$ growth factor in the normal direction.
Figure \ref{fig:oat15a_meshes} displays a view of the three meshes employed here.
The nomenclature $100\times100$ cells in the coarse mesh, Fig.\ \ref{fig:oat15a_meshes}a, means there are 100 cells both along the airfoil and the normal direction.
The same is valid for the other meshes.

\begin{figure}[bt!]
\centering
\subfloat[Coarse mesh.]{\includegraphics[trim={0.4cm 0.1cm 0.9cm 0.0cm},clip,width=.33\textwidth]{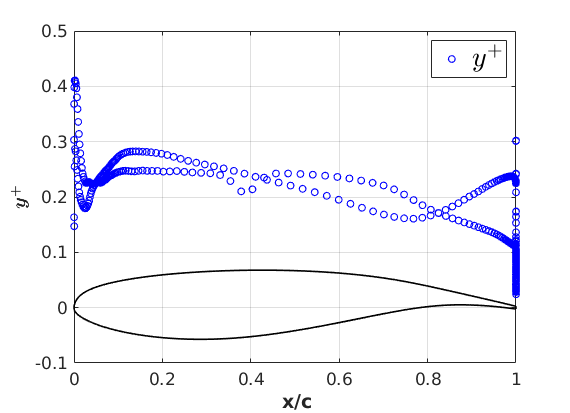}} \hspace{0.1cm}
\subfloat[Medium mesh.]{\includegraphics[trim={0.3cm 0.1cm 0.9cm 0.0cm},clip,width=.32\textwidth]{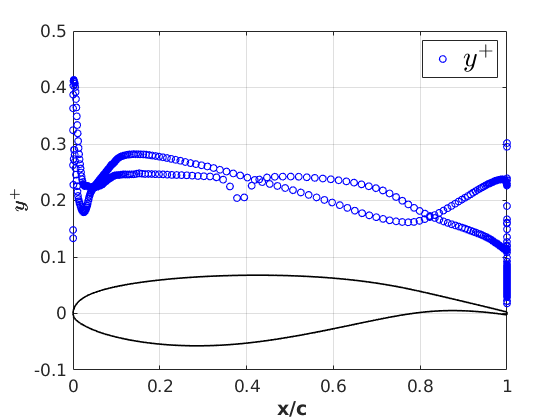}} \hspace{0.1cm}
\subfloat[Fine mesh.]{\includegraphics[trim={0.3cm 0.1cm 0.9cm 0.0cm},clip,width=.32\textwidth]{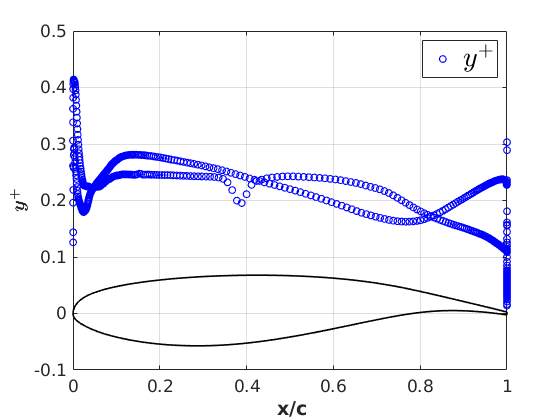}}
\vspace{-5pt}
\caption{Values of $y^+$ over the OAT15A airfoil for the three meshes used in this work.}
\label{fig:oat15a_yplus}
\end{figure}

These grids were built according to experience from past research of the group.
The three meshes follow the recommended $y^+$ spacing of $y^+ \le 1$ for the first cell center from the wall over the entire airfoil.
This is a common practice in aeronautical applications in order to ensure a good resolution of the wall effects in the simulations by the turbulence models.
Figure \ref{fig:oat15a_yplus} shows the $y^+$ values over the airfoil for the three meshes employed in this test case.

The results are compared to experimental data \cite{oat15a} and to results from a version of the SST turbulence model previously implemented in the code \cite{leonardo2019}.
In the TMR web page \cite{fptmr}, this version of the SST model is referred to as the SST-2003 turbulence model \cite{menterKuntzLangtry2003}.
Tables \ref{tab:oat15a_cl} and \ref{tab:oat15a_cd}, respectively, show the lift and drag coefficient values obtained with each turbulence model for each level mesh.
The experimental data of the aerodynamic coefficients for this flow condition were extracted by interpolation from plots available in Ref.\ \cite{oat15a}.
The approximate values of aerodynamic coefficients from experimental data are $C_L = 0.5949$ and $C_D = 0.0106$.
The percentage presented in Tabs.\ \ref{tab:oat15a_cl} and \ref{tab:oat15a_cd} refers to the percentage of the error in relation to the experimental values.

\begin{table}[hbt!]
\caption{\label{tab:oat15a_cl} Lift coefficients ($C_L$) obtained for the OAT15A airfoil case.}
\vspace{-5pt}
\centering
\begin{tabular}{lcccccc}
	\toprule
	Level mesh & SST 2003 & \% \textsubscript{SST} & NLBSL & \% \textsubscript{NLBSL} & NLBSL-V2 & \% \textsubscript{NLBSL-V2} \\ \midrule
	Coarse  & 0.68081 & 14.4 & 0.68221 & 14.7 & 0.66006 & 11.0 \\
	Medium & 0.68216 & 14.7 & 0.68257 & 14.7 & 0.66033 & 11.0 \\
	Fine   & 0.68329 & 14.9 & 0.68368 & 14.9 & 0.66122 & 11.1 \\
	\bottomrule
\end{tabular}
\end{table} 

\vspace{-20pt}

\begin{table}[hbt!]
\caption{\label{tab:oat15a_cd} Drag coefficients ($C_D$) obtained for the OAT15A airfoil case. Values in counts.}
\vspace{-5pt}
\centering
\begin{tabular}{lcccccc}
	\toprule
	Level mesh & SST 2003 &  \% \textsubscript{SST} & NLBSL & \% \textsubscript{NLBSL} & NLBSL-V2 & \% \textsubscript{NLBSL-V2} \\ \midrule
	Coarse  & 126.51 & 19.3 & 129.76 & 22.4 & 121.11 & 14.3 \\
	Medium & 124.00 & 17.0 & 127.79 & 20.6 & 118.91 & 12.2 \\
	Fine   & 122.10 & 15.2 & 126.86 & 19.7 & 117.87 & 11.2 \\
	\bottomrule
\end{tabular}
\end{table}

The $C_L$ results in Tab.\ \ref{tab:oat15a_cl} show that the percentage error variation is minimal with the mesh refinement using the same turbulence model.
The NLBSL-V2 results exhibit a lower percentage error compared to the other models.
Looking at the $C_D$ coefficients in Tab.\ \ref{tab:oat15a_cd}, the error is larger for the three turbulence models compared to the error of the $C_L$ coefficients.
Furthermore, the $C_D$ coefficients are affected more significantly by changes in mesh refinement.
However, despite this sensitivity, the variations between consecutive mesh levels for the same turbulence model are lower than $2\%$.
This is valid for the three turbulence models.

These results show that mesh independence has not yet been achieved.
However, such changes in aerodynamic coefficient values are considered very small.
Given the purpose of this work of evaluating the ability of nonlinear turbulence models to represent turbulent flows, the fine mesh is considered sufficiently refined to continue the investigations of this test case.
This disparity between the numerical and experimental values is also attributed to the inherent limitations in the formulation of each turbulence model in accurately capturing the physical phenomena present in this flow.
It is important to observe from Tabs.\ \ref{tab:oat15a_cl} and \ref{tab:oat15a_cd} that each turbulence model seems to converge to different solutions.
That is, the values of aerodynamic coefficients are considerably different from each other.
This is expected, because, as seen in the previous case, the turbulence model is part of the physical formulation of the problem.
Therefore, the solutions from each model should be different.

\begin{figure}[t!]
\centering
\subfloat[View of the entire airfoil.]{\includegraphics[trim={2.2cm 7.5cm 3.1cm 8.2cm},clip,width=.45\textwidth] {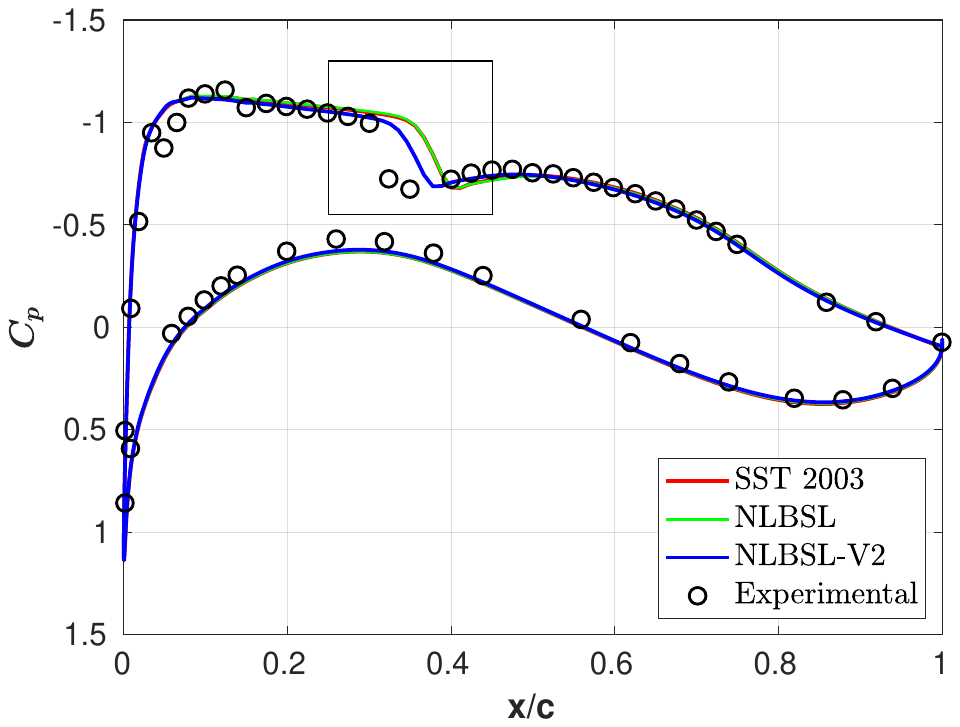}}
\hspace{0.1cm}
\subfloat[Zoomed-in view of the shock region.]{\includegraphics[trim={2.2cm 7.5cm 3.1cm 8.2cm},clip,width=.45\textwidth] {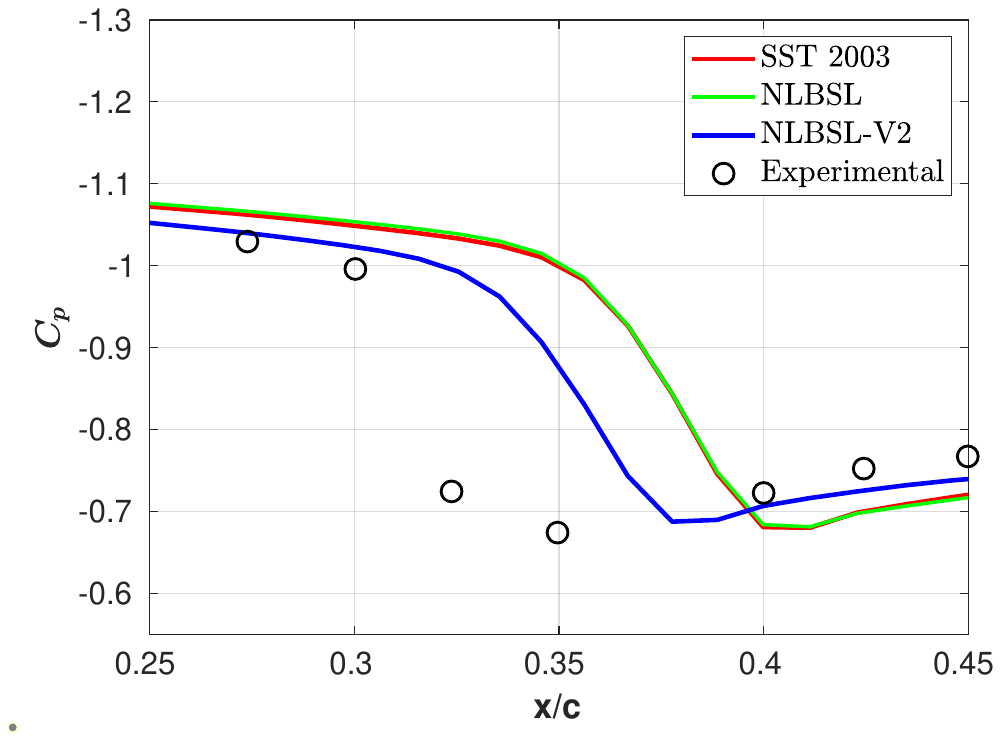}}
\vspace{-5pt}
\caption{Pressure coefficient distributions over the OAT15A airfoil using the fine mesh.}
\label{fig:oat15a_cp_zoom}
\end{figure}

Figure \ref{fig:oat15a_cp_zoom} shows the pressure coefficient distributions over the airfoil.
These distributions are from aerodynamic coefficient results shown in Tabs.\ \ref{tab:oat15a_cl} and \ref{tab:oat15a_cd}.
The square drawn in the Fig.\ \ref{fig:oat15a_cp_zoom}a highlights the shock wave region, which is displayed in an enlarged view in Fig.\ \ref{fig:oat15a_cp_zoom}b.
The three turbulence models have the same representation of the pressure coefficients on the lower surface of the airfoil, although there are small differences from the experimental data.
On the upper surface, the results calculated by the different models are also very close to each other, except for the shock wave region.
As expected, no model can be able to compute the transition close to the leading edge, at $x/c = 0.13$, approximately, since the simulations are run considering fully turbulent flow.

The solutions of the SST and NLBSL turbulence models, red and green curves, respectively, are very close to each other over all regions of the airfoil.
The NLBSL model was derived from the BSL model, an earlier version of the SST model and, originally, it was developed for high-lift flows.
In such conditions, the freestream flow has a relatively low speed, so the compressibility effects are smaller than in a transonic flow.
This is an indication of why the NLBSL model, even being a more advanced turbulence model, has a behavior similar to the SST model in this case.
During the development of a turbulence model, the model constants are determined through evaluating the model results for a set of test cases.
Depending on the physical phenomenon that one wants to represent in these test cases, the equations and constants of the model are modified, resulting in a model that works very well for cases in which the physical phenomena are similar to those used to calibrate it.
Hence, since in a transonic flow the compressibility effects are very strong and the NLBSL model was not originally calibrated for such flight conditions, its behavior is, then, similar to that provided by the SST turbulence model, which represents the original formulation from which the model was developed.

Although no turbulence model has been able to capture the shock wave location with great accuracy, the solution obtained by the NLBSL-V2 turbulence model, the blue curve, is closer to the experimental data.
Therefore, the results seem to indicate that the modification made in the production term of $\omega$ from the original NLBSL model, becoming the NLBSL-V2 turbulence model, produced a significant improvement in the ability of the model to deal with transonic flows by making it more sensitive to compressibility effects.
Thus, the behavior of the NLBSL-V2 model is the result of a more advanced turbulence model, considering an anisotropic formulation together with compressibility effects.
However, in this case, the compressibility effects are predominant over the anisotropy effects.
This can be stated because the NLBSL turbulence model, which also has an anisotropic formulation, was not able to capture the shock wave location with more accuracy than the SST model solution.
The difference between blue and green curves is only due to compressibility effects.
Given this results, the NLBSL-V2 is the turbulence model more appropriate for this test case.

\begin{figure}[t!]
\centering
\includegraphics[trim={0.3cm 0.8cm 0.3cm 0.3cm},clip,width=.45\textwidth]{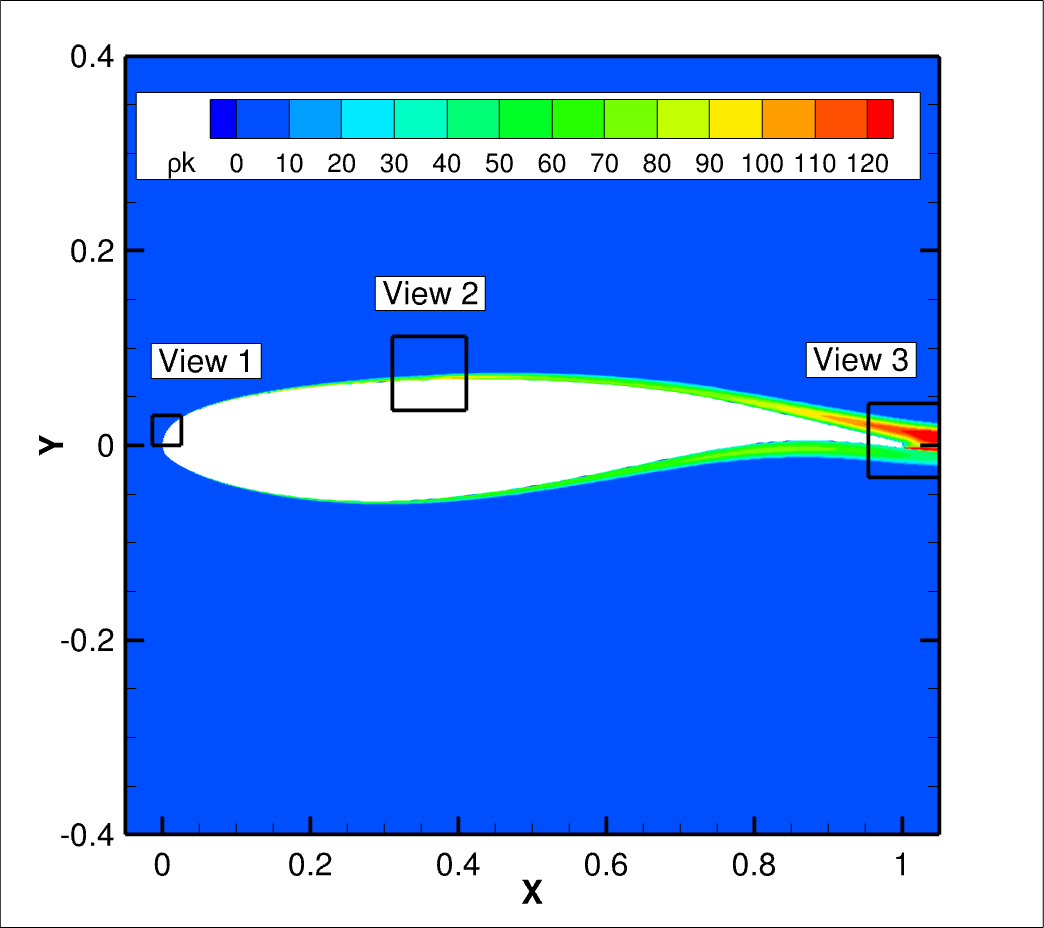}
\vspace{-5pt}
\caption{Visualization of $\rho k$ field around the OAT15A airfoil with identification of specific regions for analysis. Solution shown in the figure was obtained with the SST 2003 turbulence model using the fine mesh.}
\label{fig:oat15a_rhok_regions}
\end{figure}

For this research, it is important to understand more fully the effects of the nonlinearities of the nonlinear turbulence models in the final solution of this study case.
To achieve this objective, a more detailed analysis between these closures and the SST turbulence model is performed in the forthcoming discussion.
Figure \ref{fig:oat15a_rhok_regions} shows a visualization of the mean turbulence kinetic energy field, $\rho k$ [J/m\textsuperscript{3}], around the airfoil and identifies three specific regions for a detailed analysis.

\begin{figure}[h!]
\centering
\vspace{-10pt}
\subfloat[SST 2003]{\includegraphics[trim={0.3cm 0.3cm 0.3cm 0.3cm},clip,width=.32\textwidth]{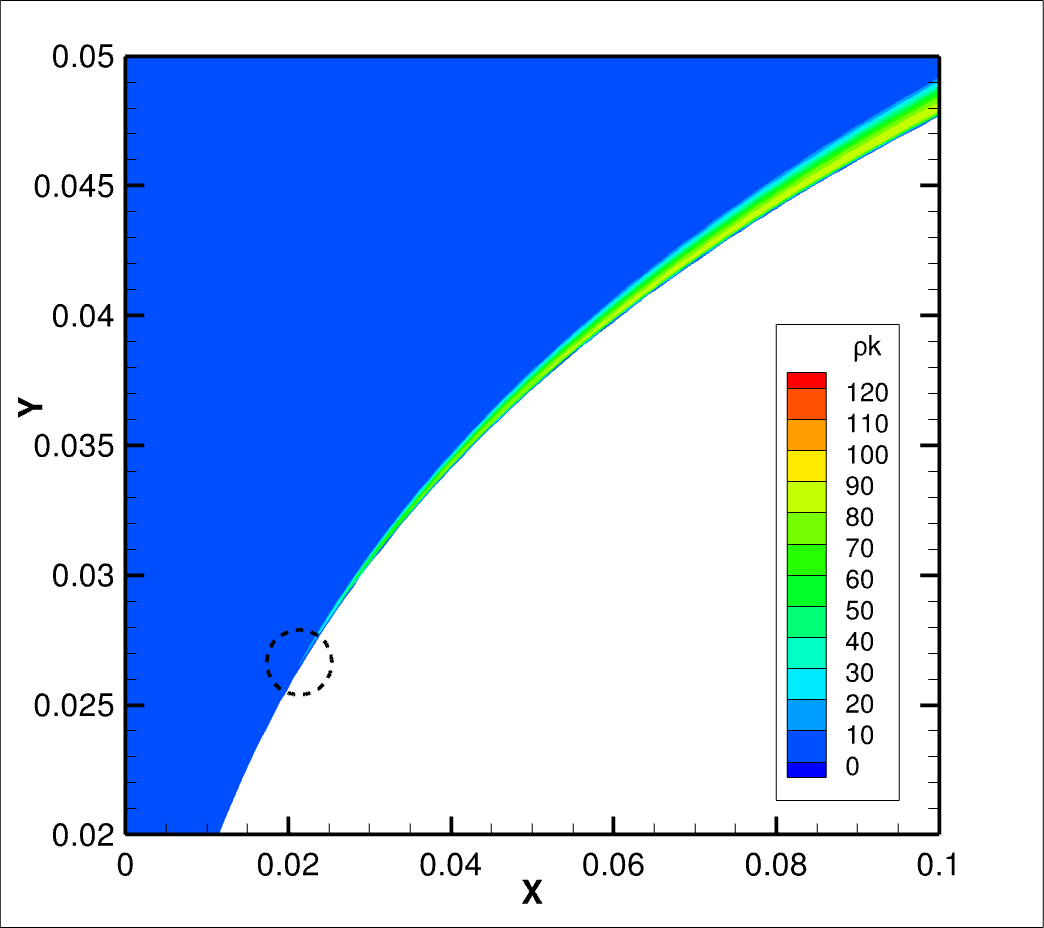}} \hspace{0.1cm}
\subfloat[NLBSL]{\includegraphics[trim={0.3cm 0.3cm 0.3cm 0.3cm},clip,width=.32\textwidth]{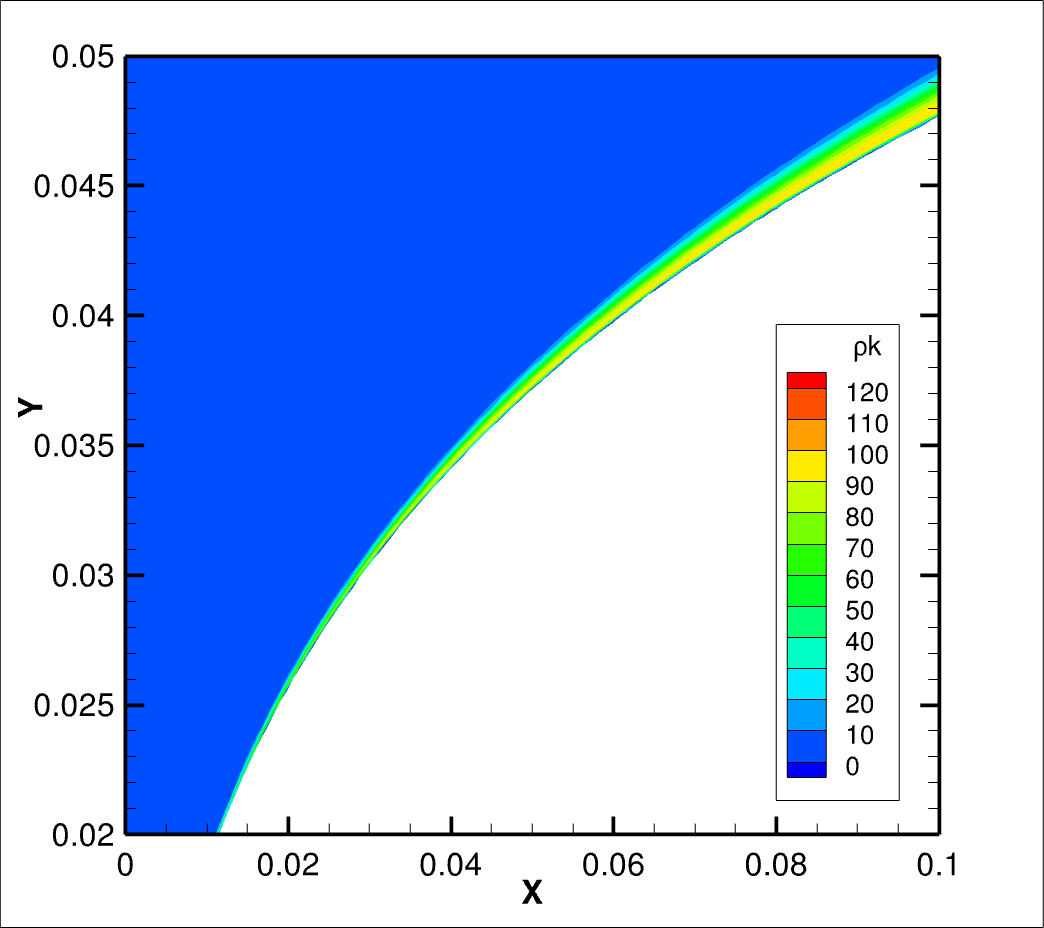}} \hspace{0.1cm}
\subfloat[NLBSL-V2]{\includegraphics[trim={0.3cm 0.3cm 0.3cm 0.3cm},clip,width=.32\textwidth]{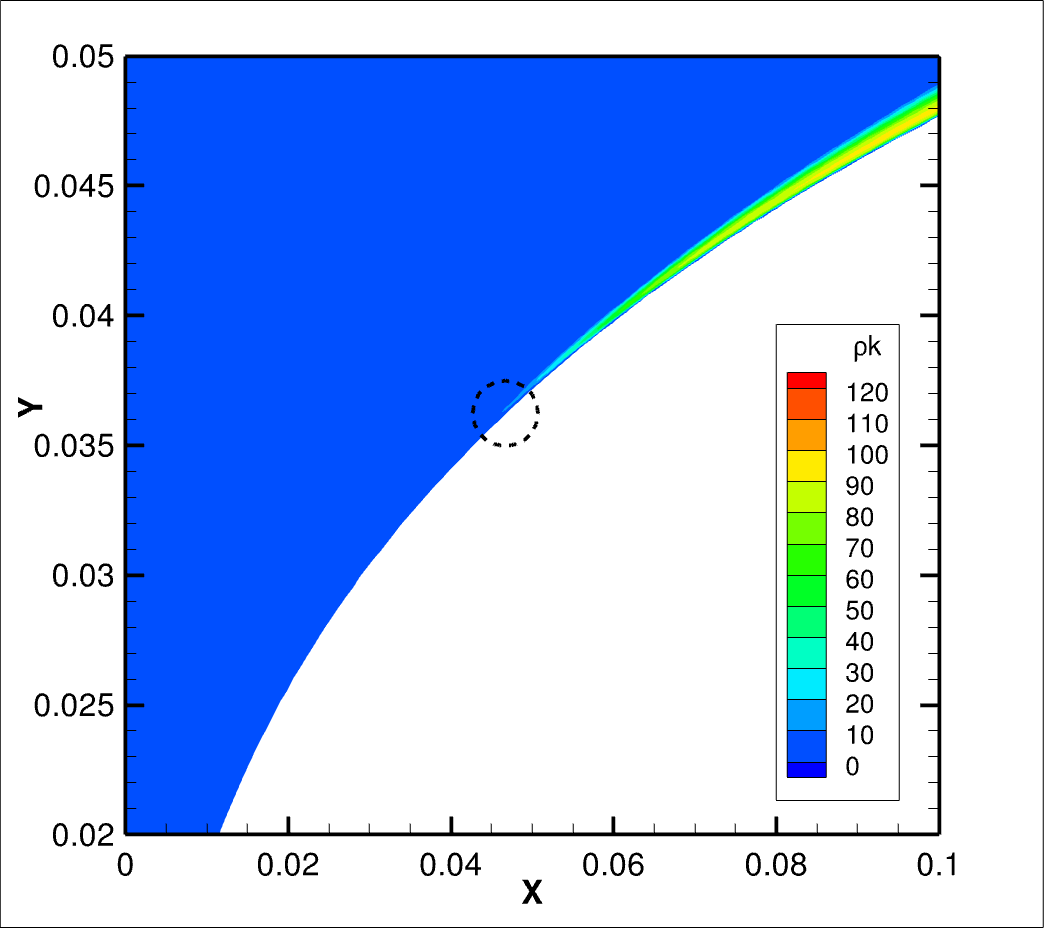}}
\vspace{-5pt}
\caption{Results for the $\rho k$ field around the OAT15A airfoil. View 1 from Fig.\ \ref{fig:oat15a_rhok_regions}.}
\label{fig:oat15a_rhok_leadingEdge}
\end{figure}

An enlarged visualization of the view 1 region is shown in Fig.\ \ref{fig:oat15a_rhok_leadingEdge}.
In this region, near the leading edge, the SST turbulence model computed a layer where there is a significant production of mean turbulence kinetic energy further upstream than the NLBSL-V2 model solution.
The circles in Figs. \ref{fig:oat15a_rhok_leadingEdge}a and \ref{fig:oat15a_rhok_leadingEdge}c indicate the beginning of the growth of this layer.
In the NLBSL result, Fig.\ \ref{fig:oat15a_rhok_leadingEdge}b, the beginning of the growth of this layer is beyond the boundaries of the plot.
This means that the NLBSL turbulence model computed the beginning of this region further upstream than the SST and NLBSL-V2 model solutions.
It is observed that, in this region, the NLBSL model computed a $\rho k$ layer around the airfoil with higher levels of $\rho k$ compared to the ones computed by the SST and NLBSL-V2 solutions, as indicated by the yellow area in Fig.\ \ref{fig:oat15a_rhok_leadingEdge}b.
It is important to underline that these regions highlighted by the circles have no relation with the laminar-turbulent transition phenomenon since the simulations are run considering fully turbulent flow.
The objective of highlighting these regions is to see how each turbulence model predicts the $\rho k$ fields and how this affects the solution of the problem.

\begin{figure}[t!]
\centering
\subfloat[SST 2003]{\includegraphics[trim={0.3cm 0.3cm 0.3cm 0.5cm},clip,width=.32\textwidth]{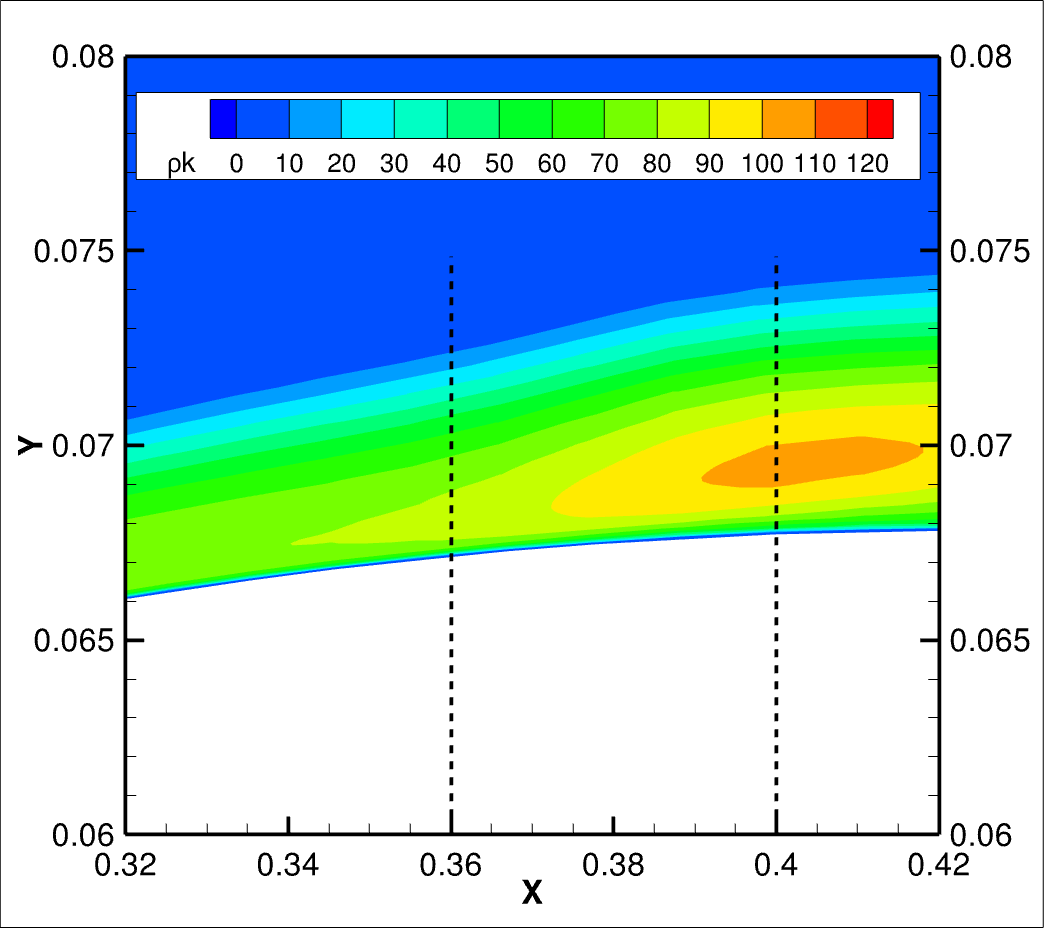}} \hspace{0.1cm}
\subfloat[NLBSL]{\includegraphics[trim={0.3cm 0.3cm 0.3cm 0.5cm},clip,width=.32\textwidth]{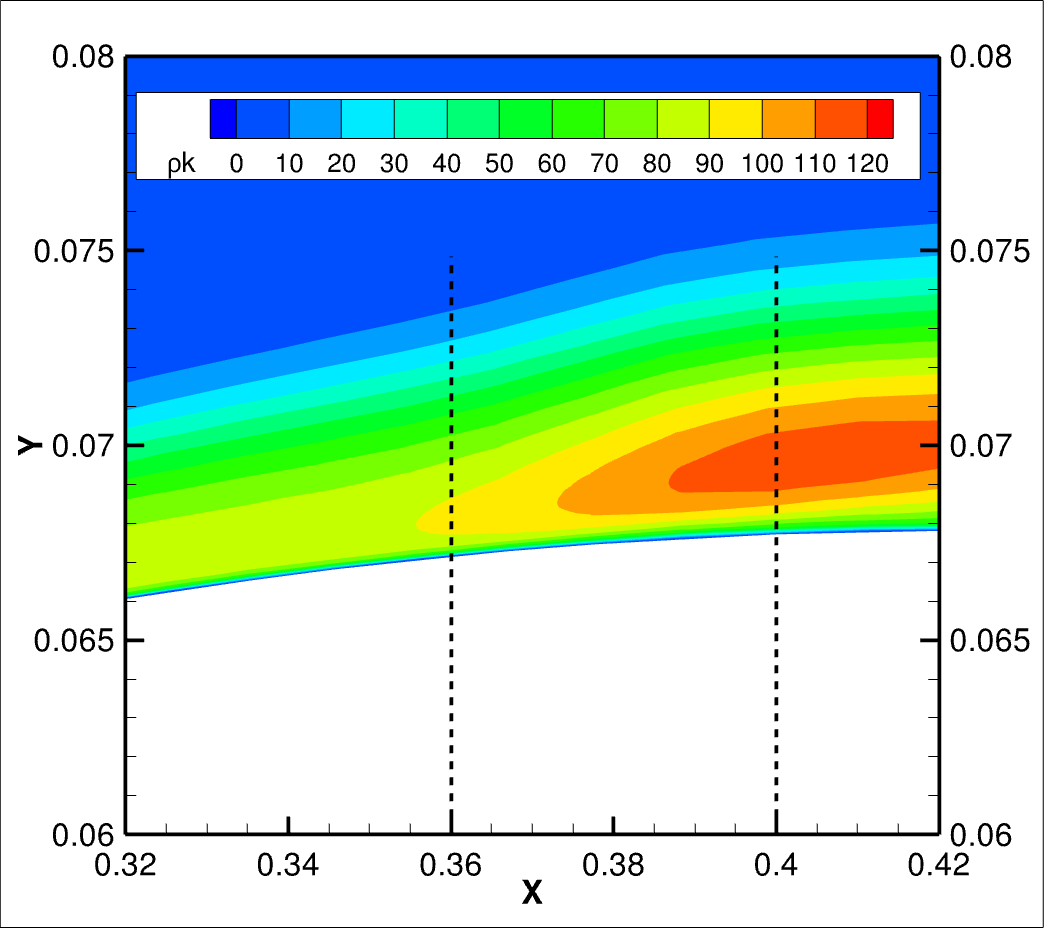}} \hspace{0.1cm}
\subfloat[NLBSL-V2]{\includegraphics[trim={0.3cm 0.3cm 0.3cm 0.5cm},clip,width=.32\textwidth]{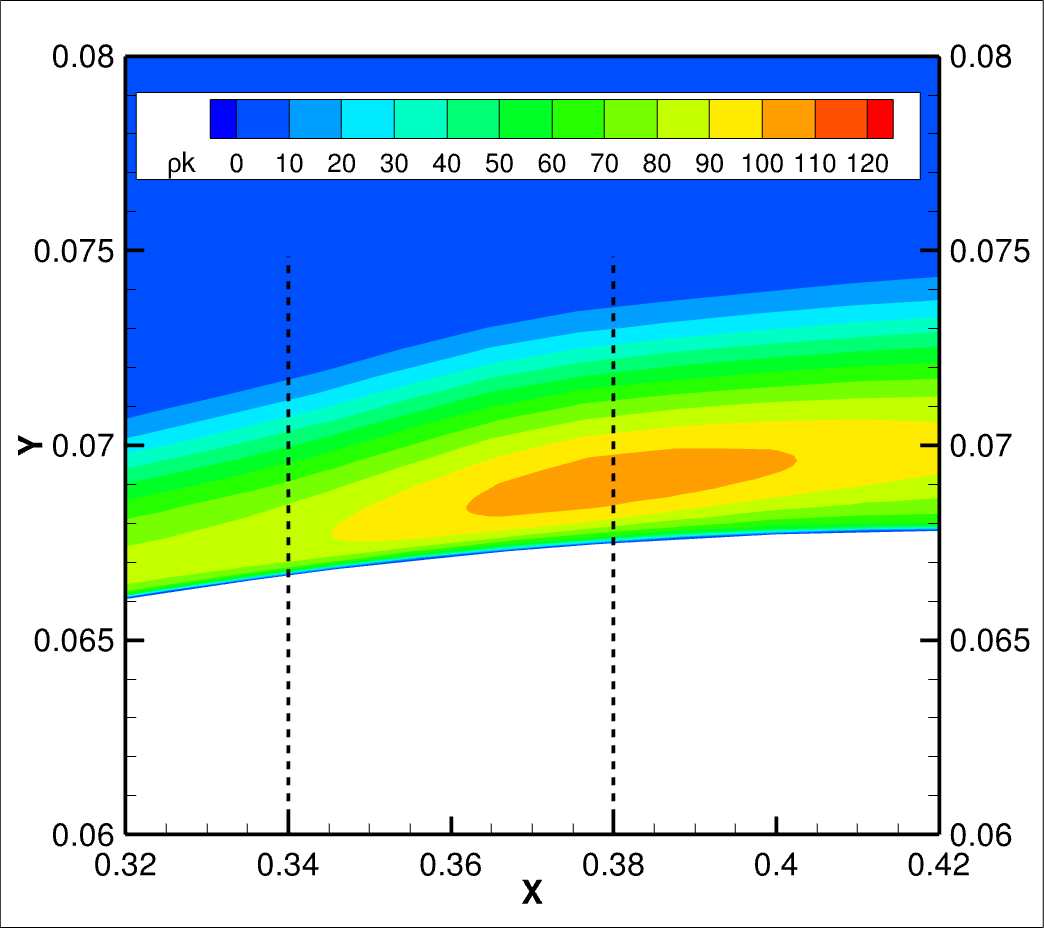}}
\vspace{-5pt}
\caption{Results for the $\rho k$ field around the OAT15A airfoil. View 2 from Fig.\ \ref{fig:oat15a_rhok_regions}.}
\label{fig:oat15a_rhok_middle}
\end{figure}

Figure \ref{fig:oat15a_rhok_middle} shows $\rho k$ contours in the region denoted as view 2 region in Fig.\ \ref{fig:oat15a_rhok_regions}. 
This region encompasses the location of the shock wave.
The dashed lines indicate the rough location of the shock wave obtained by each turbulence model.
For the three turbulence models, it is observed that there is a layer with significant production of mean turbulence kinetic energy immediately downstream of the shock wave.
This peak in production of $\rho k$ is considerably larger in the NLBSL solution compared to the other turbulence models.
One can also observe that the layer with a significant production of mean turbulence kinetic energy immediately after the shock wave is thicker in the NLBSL solution.
In the NLBSL-V2 model solution, the concentration of mean turbulence kinetic energy slightly after the shock appears to have a larger spread that in the linear SST model, as indicated by the orange area in Figs. 6a and 6c.

\begin{figure}[h!]
\centering
\vspace{-15pt}
\subfloat[SST 2003]{\includegraphics[trim={0.3cm 0.3cm 0.3cm 0.3cm},clip,width=.31\textwidth]{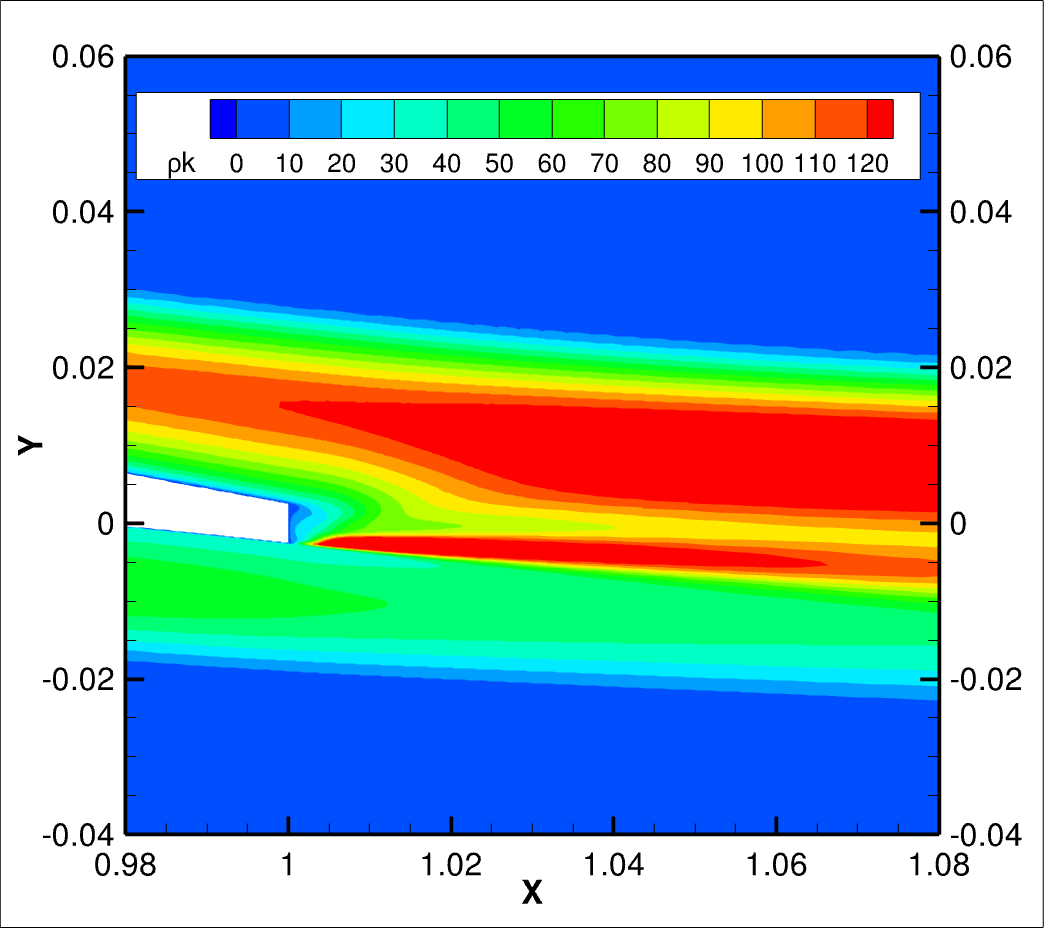}} \hspace{0.3cm}
\subfloat[NLBSL]{\includegraphics[trim={0.3cm 0.3cm 0.3cm 0.3cm},clip,width=.31\textwidth]{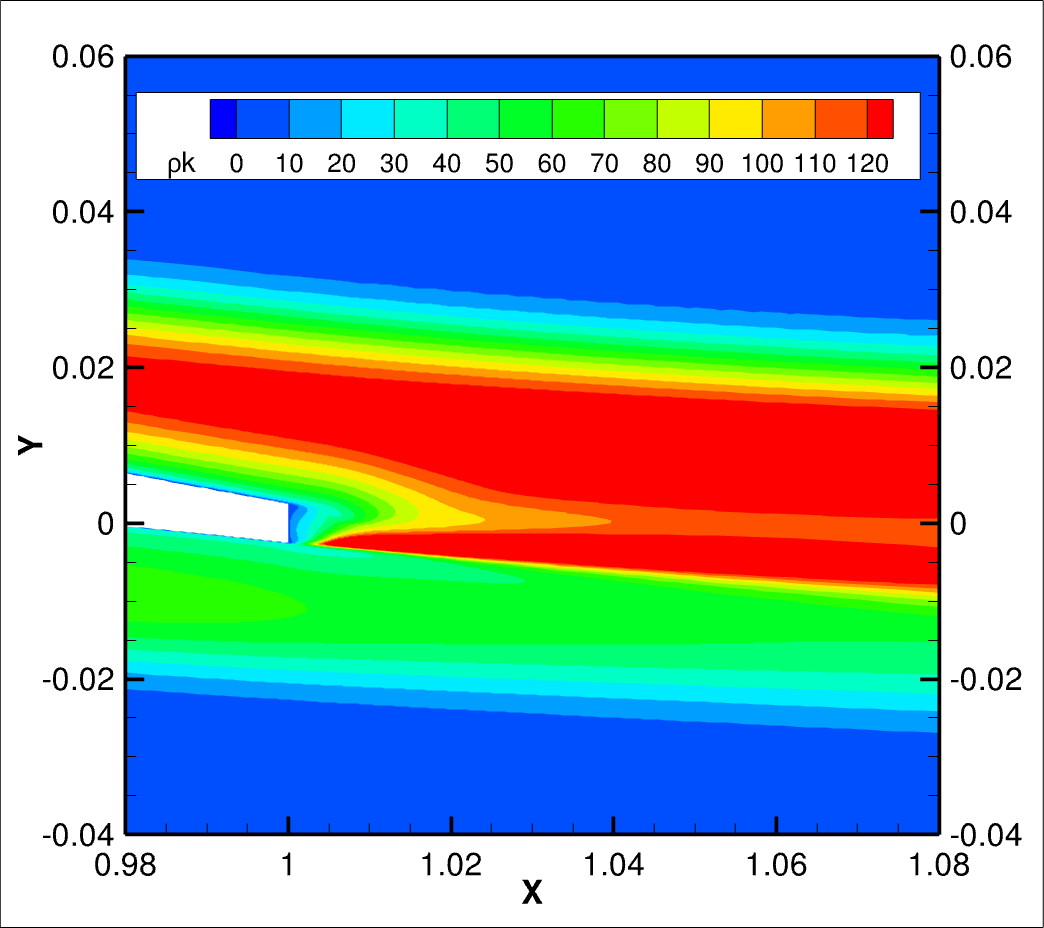}} \hspace{0.3cm}
\subfloat[NLBSL-V2]{\includegraphics[trim={0.3cm 0.3cm 0.3cm 0.3cm},clip,width=.31\textwidth]{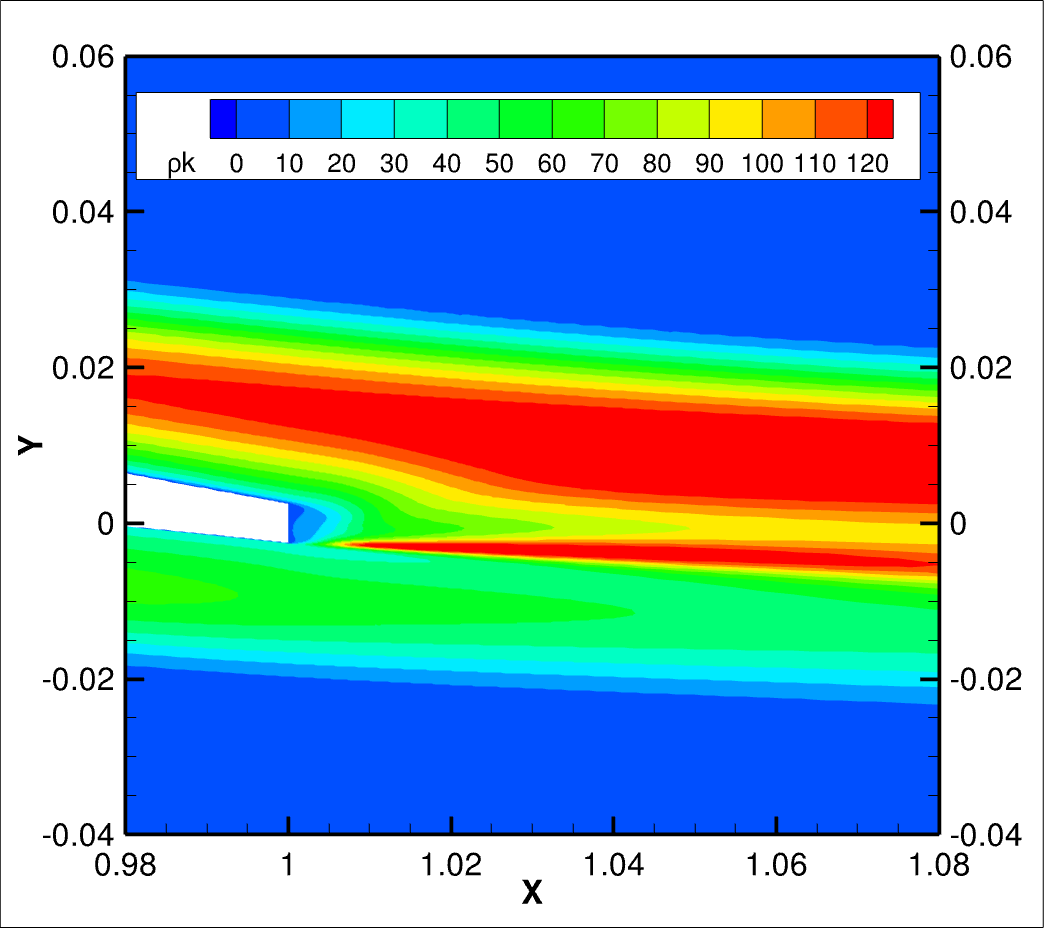}}
\vspace{-5pt}
\caption{Results for the $\rho k$ field around the OAT15A airfoil. View 3 from Fig.\ \ref{fig:oat15a_rhok_regions}.}
\label{fig:oat15a_rhok_trailingEdge}
\end{figure}

These results seem to suggest that there are no characteristics in the physics of the flow solved by each turbulence model that could easily justify such different locations of the represented shock waves.
For instance, the NLBSL turbulence model compute larger $\rho k$ levels near the shock wave and a layer of $\rho k$ thicker than the linear SST model. 
However, the location of the shock wave for these two solutions is the same.
Moreover, the thickness of the layer with significant production of mean turbulence kinetic energy is approximately the same for the SST and NLBSL-V2 turbulence models, Figs. \ref{fig:oat15a_rhok_middle}a and \ref{fig:oat15a_rhok_middle}c.
Furthermore, despite the larger spread in the concentration of $\rho k$ immediately after the shock wave computed by the NLBSL-V2 model, the levels of $\rho k$ are similar for both solutions.
Nevertheless, as discussed earlier, the solutions indicate a significant improvement in the capability of the NLBSL-V2 turbulence model to position the shock in transonic flows over the linear SST model.

Figure \ref{fig:oat15a_rhok_trailingEdge} shows the region denoted as view 3 region in Fig.\ \ref{fig:oat15a_rhok_regions}, which is the airfoil trailing edge region.
It is near of this region that occurs the peak of production of mean turbulent kinetic energy. 
This visualization shows a larger spreading of higher levels of $\rho k$ for the NLBSL model solution. 
The maximum value of turbulent kinetic energy in the whole field is observed in the NLBSL model solution, reaching a value of about 233 J/m\textsuperscript{3}. 
The linear SST turbulence model computed the maximum value of 208 J/m\textsuperscript{3}. 
The value achieved by the NLBSL-V2 solution is very different from the other turbulence models. 
For the NLBSL-V2 solution, the maximum value of $\rho k$ in the whole field is about 150 J/m\textsuperscript{3} .

\begin{figure}[h!]
\centering
\subfloat[SST]{\includegraphics[trim={2cm 7.5cm 3.3cm 7cm},clip,width=.31\textwidth]{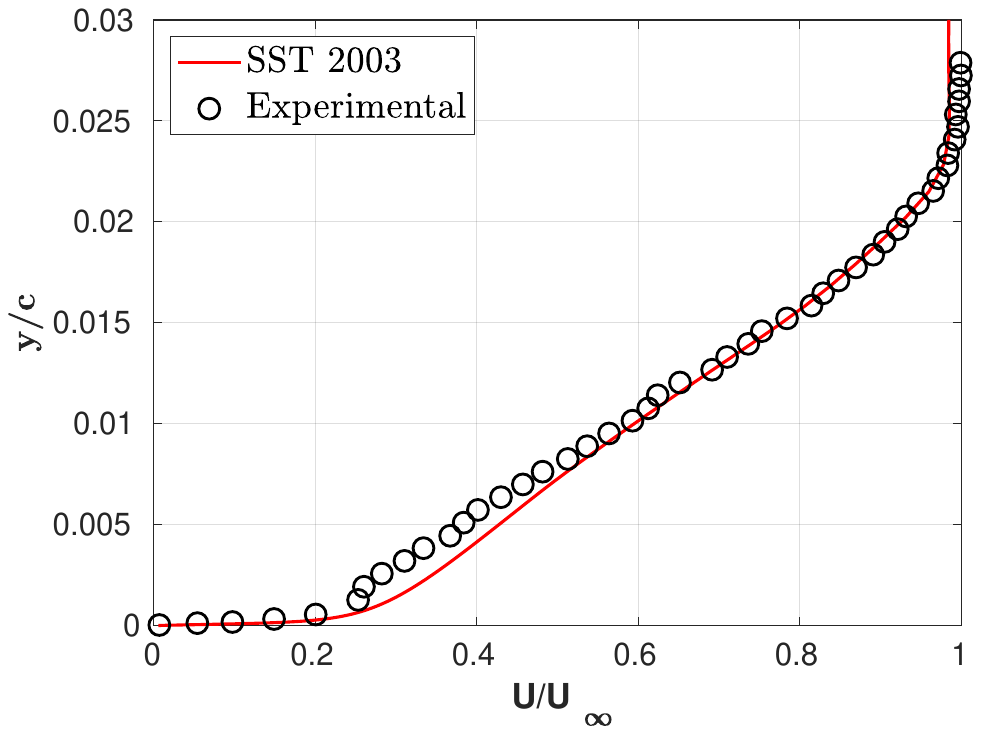}} \hspace{0.3cm}
\subfloat[NLBSL]{\includegraphics[trim={2cm 7.5cm 3.3cm 7cm},clip,width=.31\textwidth]{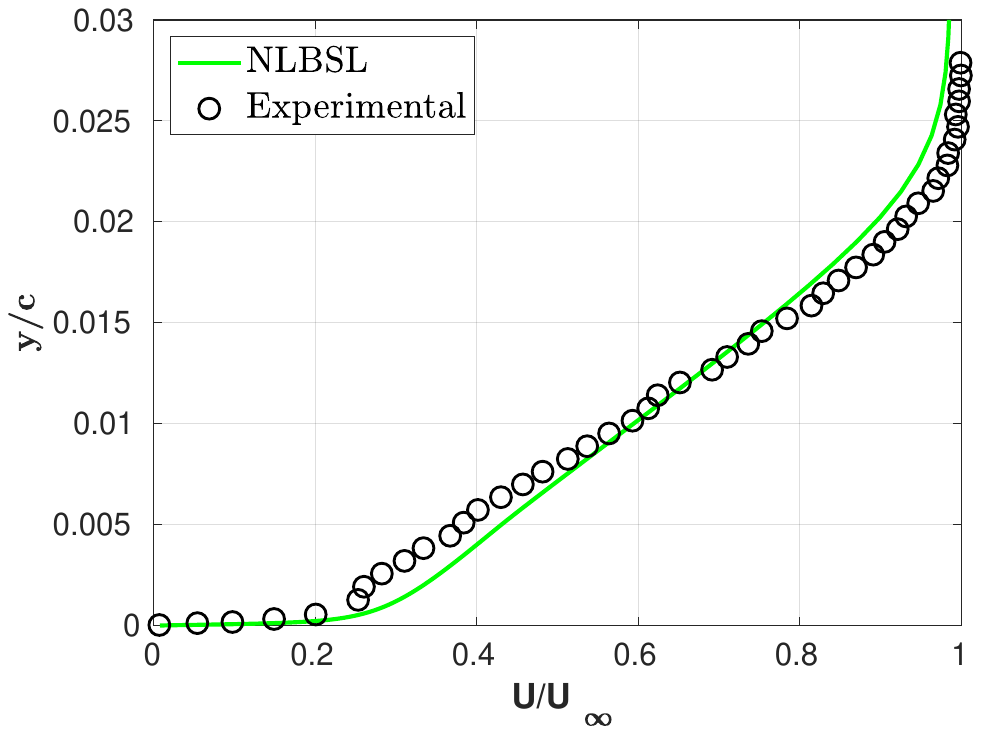}} \hspace{0.3cm}
\subfloat[NLBSL-V2]{\includegraphics[trim={2cm 7.5cm 3.3cm 7cm},clip,width=.31\textwidth]{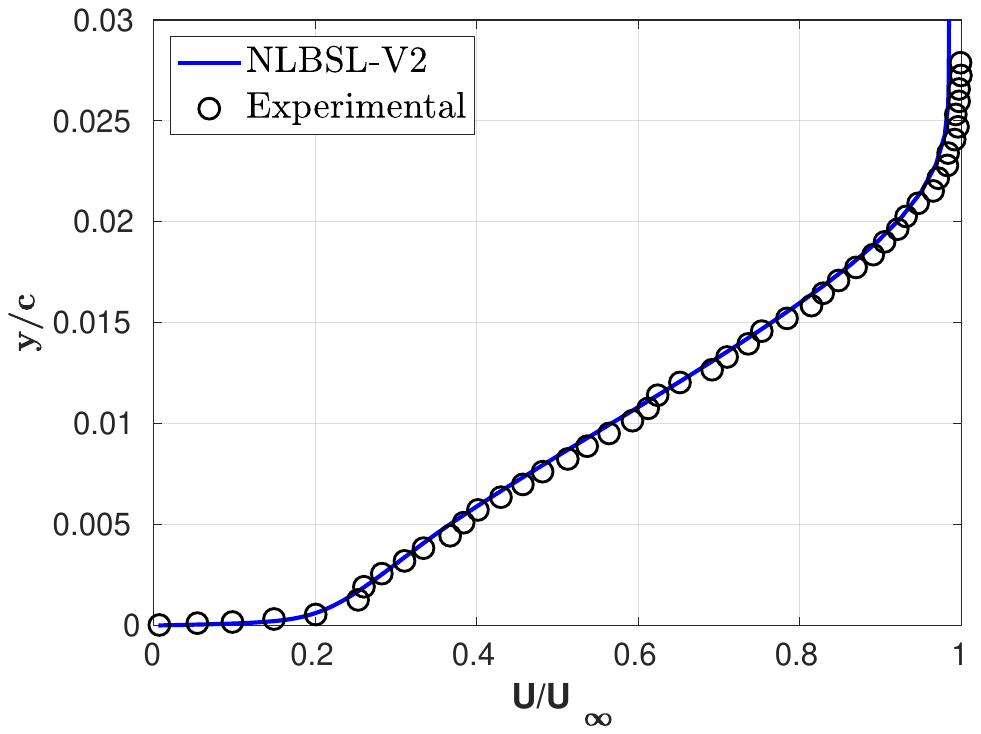}}
\vspace{-5pt}
\caption{Numerical and experimental boundary layers at $x/c=95\%$ over the OAT15A airfoil.}
\label{fig:oat15a_velocityProfile}
\end{figure}

Figure \ref{fig:oat15a_velocityProfile} shows the velocity profiles of the boundary layer made dimensionless by the freestream velocity.
The velocity profile is evaluated at $x/c = 95\%$ of the chord of the airfoil, near the trailing edge.
The numerical solutions are compared to experimental data.
The boundary layer profile represented by the NLBSL-V2 turbulence model is in excellent agreement with the experimental data. 
The results presented show that the use of a more advanced turbulence model may have a very significant positive effect on the final solution for this test case.

Table \ref{tab:oat15a_compCost} presents a relative computational cost estimate for the three turbulence models, considering the simulations of the flow over the OAT15A airfoil using the fine mesh.
The estimation was made based on running 50000 iterations and are normalized by the cost of the SST solution.
The nonlinear turbulence models have an extra cost compared to the linear turbulence model.
However, considering the fairly significant improvement in the results obtained from the NLBSL-V2 model, this increase in the computational cost does not seem to be really relevant for industrial applications.
An extra cost for the nonlinear turbulence models is expected because nonlinear relations were included in the formulation of these models.
However, it is necessary to improve these turbulence models and validate them using a larger number of test cases in order to justify their inclusion in the industrial routines.

\begin{table}[tb!]
\captionsetup{justification = centering}\centering
\caption{Computational cost estimates for OAT15A airfoil simulations using the fine mesh. The values correspond to the cost of 50000 iterations and are normalized by the cost of the SST 2003 solution.}
\vspace{-5pt}
\label{tab:oat15a_compCost}
\begin{tabular}{ccccc}
	\toprule
	Mesh Level & N\textsuperscript{\underline{o}} Volumes & SST 2003 & NLBSL & NLBSL-V2 \\
	\midrule
	Fine   & 200704 & 1 & 1.12 & 1.13 \\
	\bottomrule
\end{tabular}
\end{table}


\subsection{Subsonic Flow over NACA 0012 Airfoil}
\label{sec:naca0012}

The third test case is the subsonic flow over the NACA 0012 airfoil, a validation case also made available by the TMR web page \cite{fptmr}.
This case was chosen to investigate the behavior of the nonlinear turbulence models addressed here at low Mach number and, eventually, also address cases at high angles of attack.
An initial study for the airfoil with an angle of attack, $\alpha$, of 0 degrees is reported here.
At the time of submission of this work, the complete study of this case, including other angles of attack, is still in progress.

\begin{figure}[h!]
\centering
\subfloat[Overview of the entire airfoil]{\includegraphics[trim={1cm 1cm 1cm 1cm},clip,width=.48\textwidth]{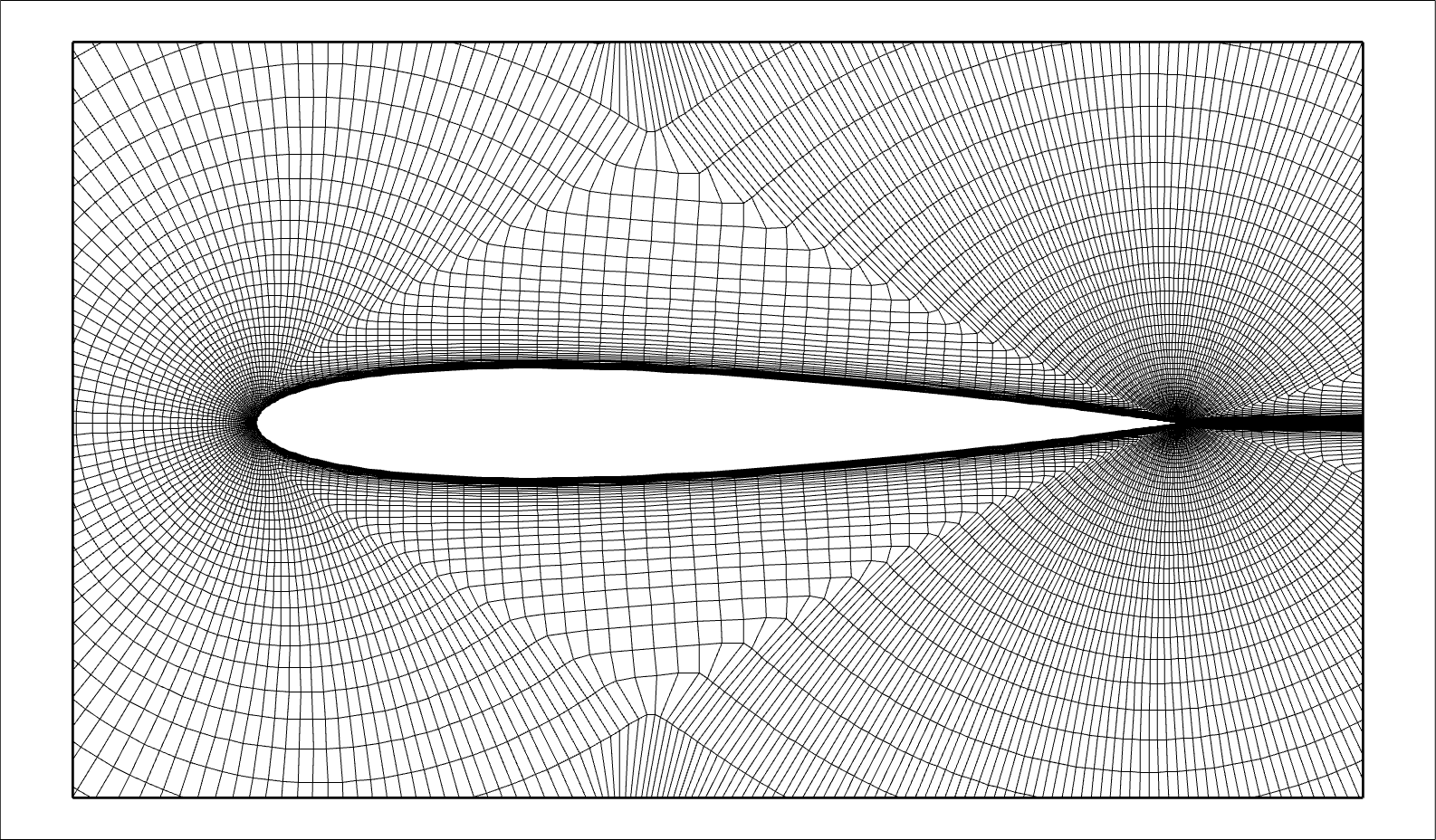}}
\subfloat[Values of $y^+$ over the airfoil]{\includegraphics[trim={1cm 7.3cm 2cm 8cm},clip,width=.4\textwidth]{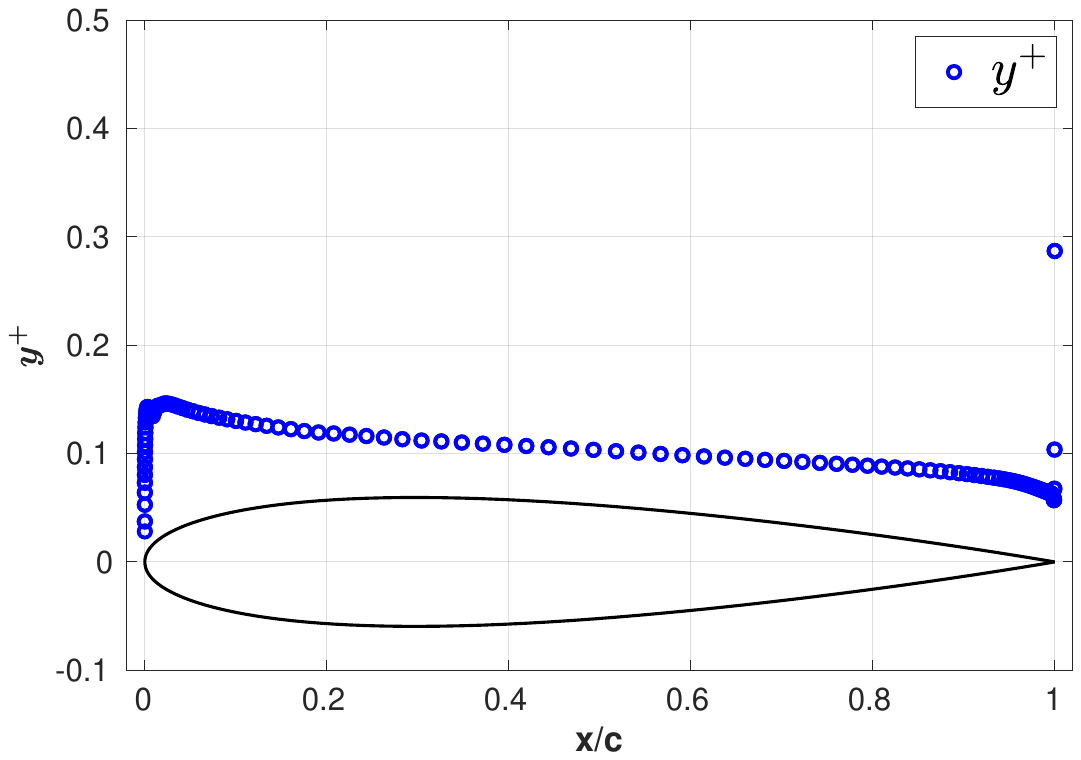}}
\vspace{-5pt}
\caption{Mesh used in the NACA 0012 airfoil case and values of $y^+$ over the airfoil.}
\label{fig:naca0012_mesh}
\end{figure}

The flow conditions are freestream Mach number 0.15, $Re = 6\times 10^6$ based on the airfoil chord with 1 m in length, an air temperature of 300 K, and the airfoil angle of attack is 0 degrees.
The preliminary results presented are obtained using a single mesh.
Figure \ref{fig:naca0012_mesh}a shows an overview of the grid over the airfoil.
The recommended $y^+$ spacing for the first cell center from the wall over the entire airfoil is ensured, as can be observed in Fig.\ \ref{fig:naca0012_mesh}b.
This mesh is taken from Ref.\ \cite{fptmr}, where it is labeled as the fifth mesh from the family II of unstructured grids available on the TMR website for this configuration.
It consists of hexahedrals and contains 57344 cells, with 257 points on the airfoil surface.
The external boundary is located at 500 chords from the airfoil, where the non-reflective farfield boundary conditions are imposed.
The airfoil assumes an adiabatic solid wall with a non-slip condition.

Table \ref{tab:n0012_drag} shows the values of the drag coefficients obtained with each turbulence model.
The results are compared with data from Refs.\ \cite{ladson1988aerodynamicCoef,mcCroskey} for this flow condition.
The drag coefficients from Ladson \cite{ladson1988aerodynamicCoef} were obtained experimentally for different angles of attack.
For the case $\alpha = 0$, the drag coefficient is $C_D \approx 0.0080651$, obtained by interpolation from its $C_L$ \textit{vs} $C_D$ experimental curve.
From McCroskey \cite{mcCroskey}, its experimental average curve gives the reference drag coefficient of $C_D = 0.0082176$.
In Tab.\ \ref{tab:n0012_drag}, the symbol $\% _{ER}$ represents the percentage of error between each computed solution and the reference data.
The lift coefficients obtained are approximately zero for the three turbulence models used here, as well as in the reference data.

\begin{table}[htb!]
\captionsetup{justification = centering}
\centering
\caption{Drag coefficients obtained by each turbulence model for the NACA 0012 test case with $\alpha = 0 \deg$. Experimental data from Refs.\ \cite{ladson1988aerodynamicCoef,mcCroskey} are used for comparison.}
\vspace{-5pt}
\label{tab:n0012_drag}
\begin{tabular}{lc|cc}
	\toprule
	& $C\textsubscript{D}$ & $\%_{ER}$ Ladson & $\%_{ER}$ McCroskey \\
	\toprule
	SST 2003 & 0.0080025 & 0.8 & 2.6 \\
	\midrule
	NLBSL    & 0.0084625 & 4.9 & 3.0 \\
	\midrule
	NLBSL-V2 & 0.0079525 & 1.4 & 3.2 \\
	\bottomrule
\end{tabular}
\end{table}

The drag coefficient value computed by the NLBSL turbulence model is overestimated comparing with the reference data.
Its error relative to values of Ladson is significantly different from the results of the other models, and it is also the highest error among them.
However, when compared to the data from McCroskey, the error from NLBSL turbulence model is not substantially different from values of the SST and the NLBSL-V2 models.
The drag coefficient computed by the NLBSL-V2 turbulence model is closer to the result of the SST model.
This behavior is interesting because, as discussed in Sec.\ \ref{sec:oat15a} regarding the OAT15A airfoil test case, the pressure coefficient distributions obtained in that case with the NLBSL model were closer to those of the SST turbulence model.
It was discussed that this proximity between NLBSL and SST model results could be explained by the compressibility effects present in the NLBSL-V2 formulation, together with the nonlinear terms of the model.
Since the flow over the OAT15A airfoil, as studied in Sec.\ \ref{sec:oat15a}, is a transonic flow, the compressibility effects are significantly more intense than in the present study case.
This characteristic of the flow made NLBSL-V2 the most appropriate model to solve that case.
However, in the present study of the NACA 0012, it is the NLBSL-V2 solution that is closer of the SST model instead of the NLBSL solution, as one might have expected from the previous test case.

\begin{figure}[h!]
\centering
\subfloat[SST 2003]{\includegraphics[trim={2cm 7.5cm 3.3cm 7cm},clip,width=.32\textwidth]{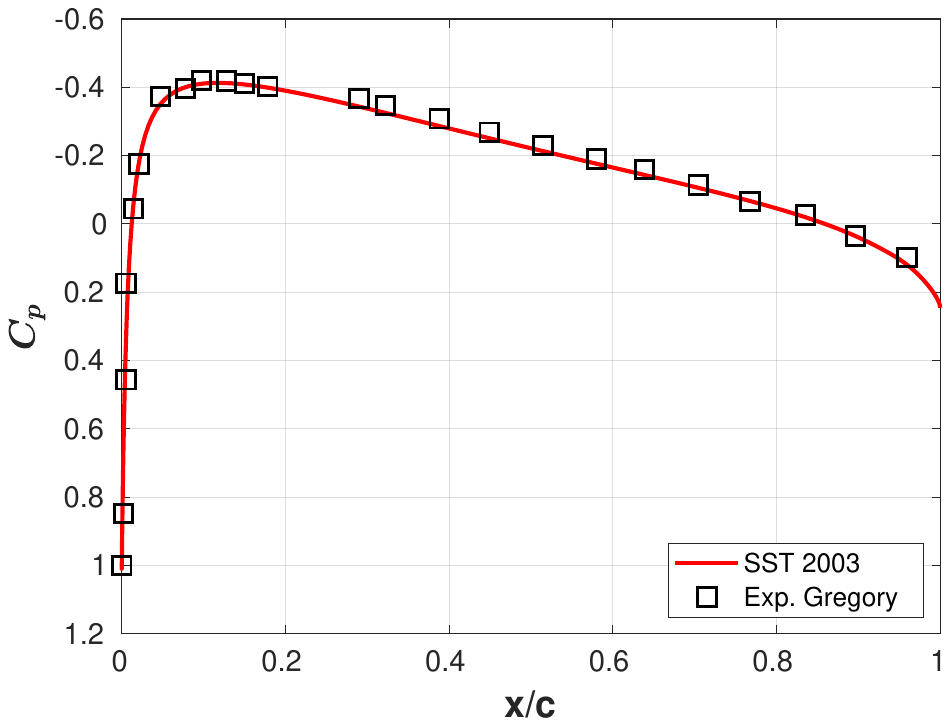}} \hspace{0.1cm}
\subfloat[NLBSL]{\includegraphics[trim={2cm 7.5cm 3.3cm 7cm},clip,width=.32\textwidth]{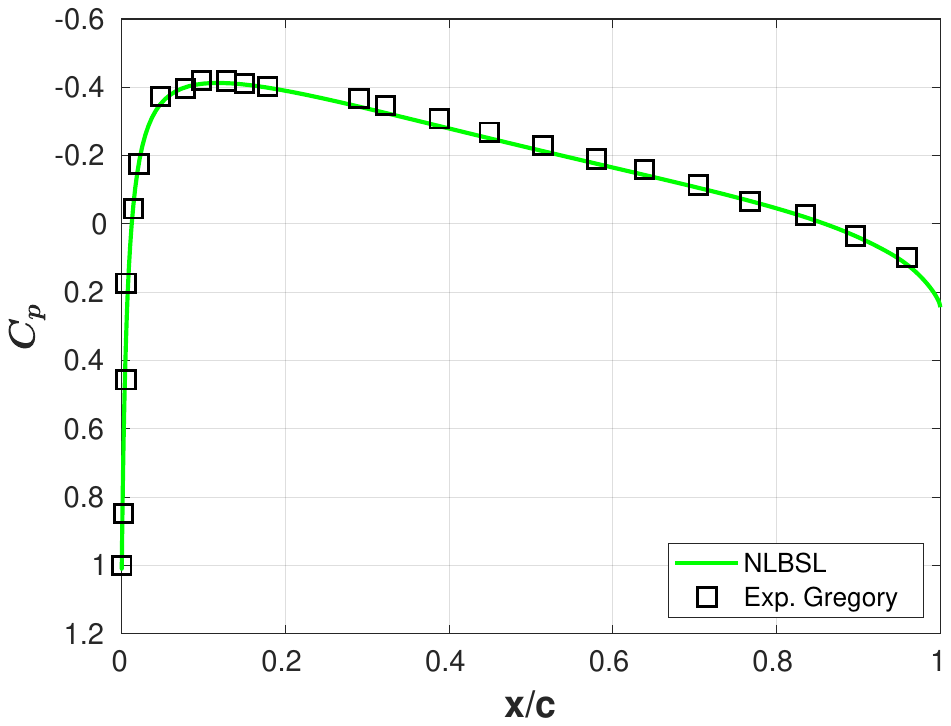}} \hspace{0.1cm}
\subfloat[NLBSL-V2]{\includegraphics[trim={2cm 7.5cm 3.3cm 7cm},clip,width=.32\textwidth]{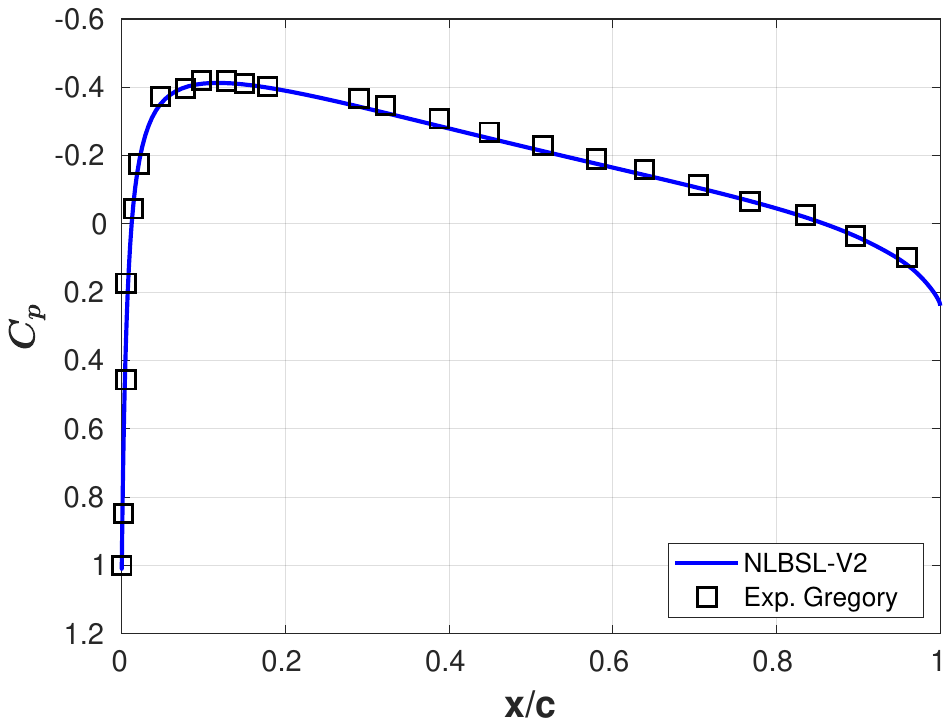}}
\vspace{-0.2cm}
\caption{Pressure coefficient distributions obtained with the three turbulence models over the NACA 0012 airfoil at $\alpha = 0 \deg$. Experimental data from Gregory \& O'Reilly available in TMR web page \cite{fptmr} are used for comparison.}
\label{fig:naca0012_cp}
\end{figure}

Figure \ref{fig:naca0012_cp} shows the pressure coefficient, $C_p$, distributions over the airfoil, obtained with each turbulence model.
The results are compared with the experimental data from Gregory \& O'Reilly, which are digitized and available on the TMR web page \cite{fptmr}.
It is observed that the three solutions presented have good agreement with the experimental data along the length of the airfoil for the angle of attack considered.
There are no significant differences between the solutions computed with each turbulence model.

The authors are aware that the mesh employed here is fairly coarse.
As discussed previously, at the time of submission of this work, this test case is still ongoing.
There is an expectation that, using finer meshes, the results presented in Tab.\ \ref{tab:n0012_drag} could be improved, with an even smaller percentage of error relative to the experimental data.
However, the results from Tab.\ \ref{tab:n0012_drag} are presented here to encourage the use of these nonlinear turbulence models in this test case.
In general, the errors in the drag coefficients presented in Tab.\ \ref{tab:n0012_drag} are very small and, with the expectation to obtain better results using finer meshes, the study of this case will continue after the submission of this work.
Moreover, the simulations of higher angles of attack for this test case with the nonlinear turbulence models is an objective of the present research.
It is being performed in order to assess the influence of the nonlinear turbulence models on computing the aerodynamic coefficients in these more complex flow cases.


\section{Concluding Remarks}

The present work is concerned with the use of nonlinear turbulence models in aeronautical applications, aiming at an improved resolution of flow features at the same time that keeping a computational cost that can be used in daily engineering practices. 
The results obtained so far with the nonlinear turbulence models in the present investigation are very encouraging. 
The results for the flat plate test case indicate the correct implementation of the two nonlinear models in the current version of the code. 
The compressibility effects present in the nonlinear formulation of the NLBSL-V2 turbulence model appear to be crucial for obtaining a better agreement on the shock wave position in the solution of transonic flow over the OAT15A airfoil.
Besides providing better fidelity in the representation of the shock wave, the results have also indicated that the additional computational costs are modest.
This is a great motivation to continue exploring these nonlinear turbulence models.
It is important to emphasize that the computational cost estimates obtained for the 2-D test case of the transonic airfoil encourage the study of the nonlinear turbulence models in order to obtain more accurate representations of complex flows for industrial applications at acceptable costs.

The initial study presented in the NACA 0012 airfoil case shows that the results obtained with the EARSMs have relatively small differences compared to the experimental data, even using a coarse mesh.
This last test case addressed has shown a more complex behavior as evidenced by the results obtained.
The main issue here is related to the fact that the drag coefficient computed with the NLBSL-V2 model for this test case is closer to the result computed with the SST turbulence model, whereas the calculations with the NLBSL model seem to yield fairly different drag coefficient value.
This behavior was unexpected, considering the previous calculations.
Of course, the preliminary results presented here require additional study in order to have broader conclusions.
However, they clearly indicate that it is necessary to explore the use of these nonlinear turbulence models much further to understand their effects on the solution of the flows addressed here and, consequently, in test cases of interest to the aeronautical industry.


\section*{Acknowledgments}
The authors are grateful to the availability of the computational resources from the Center for Mathematical Sciences Applied to Industry, CeMEAI, funded by Fundação de Amparo à Pesquisa do Estado de São Paulo, FAPESP, under the Research Grant No.\ 2013/07375-0\@. 
Further support to the second author under the same FAPESP Grant is also acknowledged.
The authors also acknowledge the support for the present work through a doctoral scholarship to the first author under Grant No.\ 2023/09177-2, associated to the Engineering Research Center for the Aerial Mobility of the Future, FLYMOV, funded by the FAPESP Grant No.\ 2021/11258-5\@.
The authors further acknowledge the support for the present research provided by Conselho Nacional do Desenvolvimento Científico e Tecnológico, CNPq, under the Research Grant No.\ 315411/2023-6\@.
Finally, the authors are also indebted to the support provided by Coordenação de Aperfeiçoamento do Pessoal de Nível Superior, CAPES, under the Process No.\ 88887.799421/2022-00.
This study was also financed in part by CAPES, under Finance Code 001.


\bibliography{sample}
\bibliographystyle{aiaa}

\end{document}